\documentclass[pr1,longbibliography]{revtex4-1}
\usepackage{amsmath,amssymb,latexsym,epsfig,graphics,epsf}
\usepackage{hyperref}
\usepackage{graphics}
\usepackage{float}
\usepackage{footnote}
\usepackage[utf8]{inputenc}
\usepackage{amsmath,amssymb,latexsym,epsfig,graphics,epsf}
\usepackage{adjustbox}
\usepackage{blindtext}
\usepackage[T1]{fontenc}
\usepackage{lpic}
\usepackage{tabularx,booktabs}
\usepackage[dvipsnames]{xcolor}

\newcommand{\be}{\begin{equation}}
	\newcommand{\ee}{\end{equation}}
\newcommand{\fig}[1]{Fig.~\ref{#1}}
\newcommand{\Fig}[1]{Figure~\ref{#1}}
\newcommand{\eq}[1]{Eq.~(\ref{#1})}
\newcommand{\Eq}[1]{Equation~(\ref{#1})}
\newcommand{\Sect}[1]{Section~\ref{#1}}
\newcommand{\sect}[1]{Sec.~\ref{#1}}

\newcommand{\bR}{\bold R}

\newcommand{\Xeq}{X_{\rm eq}}

\begin{document}
	
	\title{The material-time description of physical aging}
	\date{\today}
	\author{Jeppe C. Dyre}\email{dyre@ruc.dk}
	\affiliation{\textit{Glass and Time}, IMFUFA, Department of Science and Environment, Roskilde University, P.O. Box 260, DK-4000 Roskilde, Denmark}
	
	\begin{abstract}
		This paper summarizes briefly the fundamentals of glass physical aging, followed by a discussion of its description in terms of the so-called material time. This approach, which was pioneered by Narayanaswamy more than half a century ago, successfully models most aging observations. The resulting so-called Tool-Narayanaswamy (TN) formalism is well-known within materials science, but less familiar to physicists and chemists. By describing the highly nonlinear aging phenomenon in terms of a modified linear-response theory, the TN formalism represents a deep insight that deserves attention also from the basic physical sciences. The linearization is arrived at by introducing an ``inner clock'', the rate of which itself ages. After detailing how this works, the paper proceeds to discuss single-parameter aging, which provides a simplification of the TN formalism that allows for calculating aging after one temperature jump directly from the data of another. Turning to the theoretical physics of aging, the connection between the material-time approach and the triangular relation of Cugliandolo and Kurchan is discussed, as well as a  suggestion that the material time reflects the distance traveled in configuration space. The latter allows for deriving the TN formalism by rewriting linear-response theory in terms of distance, thereby rationalizing why the material-time description works best for small and moderate temperature variations. The paper ends by highlighting future perspectives in the form of important open questions.\\
		
		
	\end{abstract}
	
	\maketitle

	\section{Introduction}
	
	Material properties should preferably not change over time. When material aging does take place, this usually reflects chemical changes like, e.g., when iron rusts or ultraviolet radiation degrades a polymer. For amorphous materials there is the additional possibility of \textit{physical aging} resulting entirely from molecular reorganization \cite{too46,kov63,str77,scherer}. While chemical aging in most cases is linked to surface modifications coming from interactions with the environment, physical aging reflects structural changes taking place throughout the entire material volume. The latter kind of aging, which is inevitable for glasses kept just below their glass-transition temperature but challenging to observe at lower temperatures, plays an important role at the glass transition and thus during the production of glasses. As first discussed by Simon almost a century ago \cite{sim31}, physical aging reflects the fundamental fact that any glass at any time approaches the equilibrium metastable liquid state. A quantitative description of physical aging is essential for fully exploiting the unique properties of glasses, e.g., their flexibility of composition, macroscopic isotropy, etc \cite{mau16a}.

	\begin{figure}[ht!]
		\centering
		\includegraphics[width=0.5\linewidth]{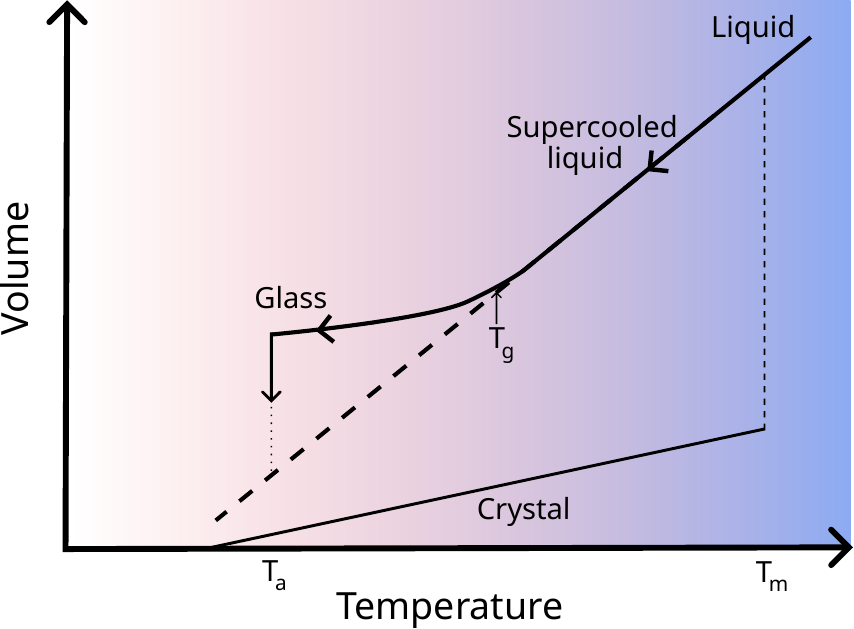}
		\centering
		\caption{\protect\begin{minipage}{0.95\linewidth} \footnotesize\baselineskip=12pt
				\rightskip=0pt plus 0pt \leftskip=0pt \parfillskip=0pt plus 1fil
				The glass transition and physical aging. Cooling a liquid from a high temperature, it becomes supercooled below the melting temperature $T_m$ and the average relaxation time starts to increase dramatically. Upon continued cooling, the system falls out of equilibrium when it does not have enough time to equilibrate. This defines the glass transition temperature $T_g$. Below $T_g$ the molecular structure is basically frozen and the thermal expansion coefficient is significantly smaller than above $T_g$. If kept for long time at a fixed (``annealing'') temperature $T_a$, the glass contracts slowly and approaches the equilibrium metastable liquid state. This is physical aging, a process that is easiest to observe close to $T_g$ because it is extremely slow at lower temperatures. Courtesy of Tina Hecksher.    
			\end{minipage}\label{fig:fig1}}
	\end{figure}

	\begin{figure}[ht!]
		\centering
		\includegraphics[width=0.75\linewidth]{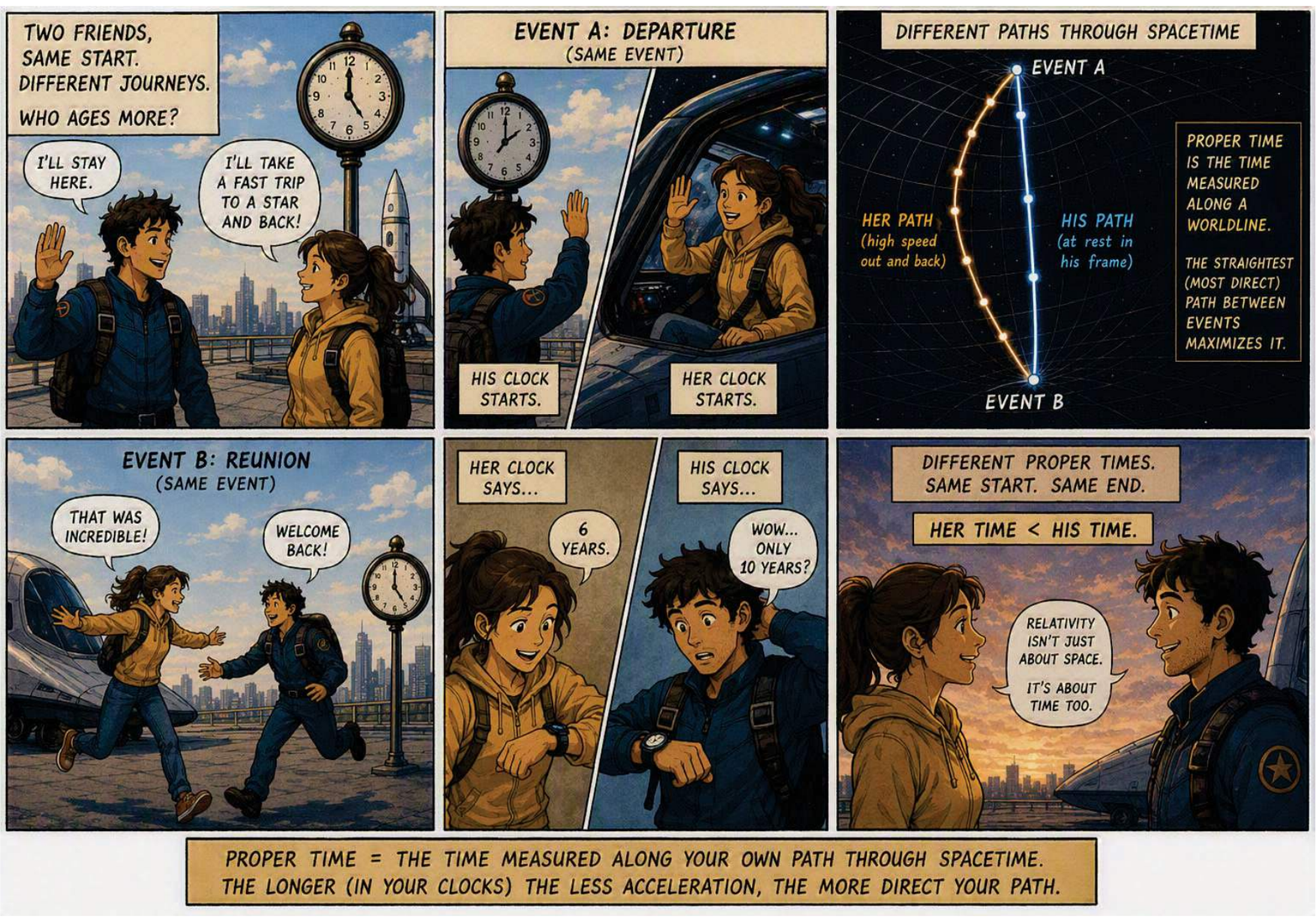}
		\centering
		\caption{\protect\begin{minipage}{0.95\linewidth} \footnotesize\baselineskip=12pt
				\rightskip=0pt plus 0pt \leftskip=0pt \parfillskip=0pt plus 1fil
				Time dilation upon fast travel. The theory of relativity introduced proper time as the time measured on the observer's clock, i.e., along the observer's path (``worldline''). The proper time is analogous to the material time of physical aging. Seen from a stationary observer, the traveler's time is slowed down. Likewise, the material time is linked to the aging system and generally differs from the laboratory time, which in the cartoon corresponds to the time of the man. A difference between the two situations is that while the traveler's clock always slows down, the material time can evolve both faster and slower than the ``laboratory'' time of the equilibrium state that is approached. Courtesy of Microsoft Copilot.
			\end{minipage}\label{fig:relativity}}
	\end{figure}

	The most important glassy materials were traditionally the oxide glasses and polymers \cite{mccrum67,str78,brawer,scherer,mck03,mck17,roth,varshneya}. Large-scale applications of chalcogenide and metallic glasses are more recent \cite{zak03,wan09,chalc_book,gal17,rut17,bon27,zha26}, while uses of ionic and peptide glasses \cite{bak22,yan25} belong to the future. For the scientific study of physical aging any glass-former will do because the basic features of physical aging are common to all glass formers \cite{maz77,str77,kov79,scherer,sch90,hod95,hut95,avr96,mal09,ode11,mic16}. Most organic liquids, for instance, are excellent glass formers below room temperature and well suited for studies of aging \cite{hec10}. Even systems like colloidal suspensions, orientationally disordered crystals, soft matter, spin glasses, and protein condensates exhibit aging characteristics very similar to those of ordinary glasses \cite{bou98,cip00,fie00,sci05a,pri09,agingbook,jaw20}. This goes beyond standard material aging, however, and will not be considered here.
	
	The glass transition takes place when a liquid upon cooling falls out of equilibrium because its relaxation time becomes too long for the system to equilibrate \cite{deb96,ang91,dyr06}. Figure 1 illustrates this for the volume monitored during cooling. Above the glass transition temperature $T_g$ the system is in stable (liquid) / metastable (supercooled liquid) equilibrium, and the thermal expansion coefficient of the system is that of the liquid state. Below $T_g$, effective motion of the atoms/molecules seizes and basically only vibrations around fixed positions remain; the thermal expansion coefficient is consequently reduced. If the cooling is stopped below $T_g$ at the annealing temperature $T_a$, the system's volume slowly approaches that of the equilibrium metastable liquid (dashed line). This is prototypical physical aging, but glass aging of course also takes place below $T_g$ when the temperature varies with time. Physical aging can likewise be induced when, e.g., the pressure or an external electric field is changed, or when light drives aging through the fast vibrational degrees of freedom. In these instances one observes many of the same characteristics as for aging following temperature jumps \cite{gab23,son23a,has26}, and for simplicity we limit the discussion below to temperature-induced aging. In industry, this is referred to as ``stabilization'' or ``annealing'' when wanted in glass production. 
	
	The purpose of this paper is to review the description of physical aging based on the \textit{material-time} concept. The fascinating idea is that each glass has its own ``inner clock'' measuring the material time, with the crucial property that the rate of the clock changes during aging \cite{nar71,maz77,scherer,dyr15,per22}. Material time was introduced in 1971 -- termed ``reduced time'' -- by Ford Motor Co. engineer Narayanaswamy while trying to model annealing and tempering processes in manufacturing auto glass \cite{nar71,nar81}. It was soon after realized that the material-time description applies also for polymer aging \cite{kov79}, and since then this approach has been used routinely in industry. 
	
	Although it is a more than 50 years old conception that glass aging is controlled by an ``inner clock'', even today many physicists and chemists are not familiar with the material-time description and how beautiful it is from a theorist's perspective by \textit{linearizing a highly non-linear phenomenon} (\sect{sec:Nar}). -- Personally, I like to think of the material time as analogous to the proper-time concept of relativity theory, which is the time read on a clock following the observer (\fig{fig:relativity}). Proper time is an intrinsic time assigned to the space-time path, independent of any external observer. Similarly, the material time is an intrinsic time assigned to a system's ``path'' in the temperature-pressure thermodynamic phase diagram, with no reference to the laboratory time. 
	
	One of the most important objectives of glass science is to explain why the $\alpha$ (main) relaxation rate of the metastable supercooled liquid decreases dramatically upon cooling \cite{ang95,edi96,ang00,dyr06,mal09,ber11,nis18,mauro,dyr26}. While a complete model of physical aging must be based on an answer to this question, we ignore it here and take a phenomenological approach, merely reminding the reader that theories of glass formation \cite{gol63} include ones in which the equilibrium relaxation rate is controlled by a macroscopic quantity such as volume \cite{str77,tur69,gre81}, entropy \cite{gib58,ada65}, energy \cite{brawer,dyr87,bou92}, or short-time elastic properties \cite{hal87,dyr96,dyr06,lar08,pha18,cia26}. Supplementing these are statistical-mechanical theories \cite{arc22} like the random first order transition (RFOT) theory \cite{wol12,bir23}, kinetically constrained models \cite{fre84,rit03}, mode-coupling theory \cite{got08,jan18}, and the elastically collective nonlinear Langevin equation (ECNLE) theory \cite{mir15,pha18,mei25}. Aging generally takes place on the $\alpha$ time scale, and the above-mentioned theories of equilibrium glass-forming liquids have all been extended to describe physical aging \cite{str78,kov79,hod91,hod97,gio05,bou92,fie00,mos02,rit03,lub04,che10,ber11,ric13,parisibog,arc22}.
	
	This article does not assume previous knowledge of physical aging. \Sect{sec:fundamentals} summarizes the fundamentals of aging, while \sect{sec:early} briefly reviews early approaches to its description. \Sect{sec:Nar} introduces the material-time concept, which removed major deficiencies of earlier treatments. \Sect{sec:SPA} presents the single-parameter-aging approach, a minimal material-time description that allows for predicting aging after one temperature jump directly from data of another. The paper in  \sect{sec:linearandMT} presents theoretical considerations on what the material time is and discusses the connection between aging and standard linear-response theory. Finally, \sect{sec:FP} summarizes important open questions in the field.

	\begin{figure}[ht!]
		\centering
		\includegraphics[width=0.33\linewidth]{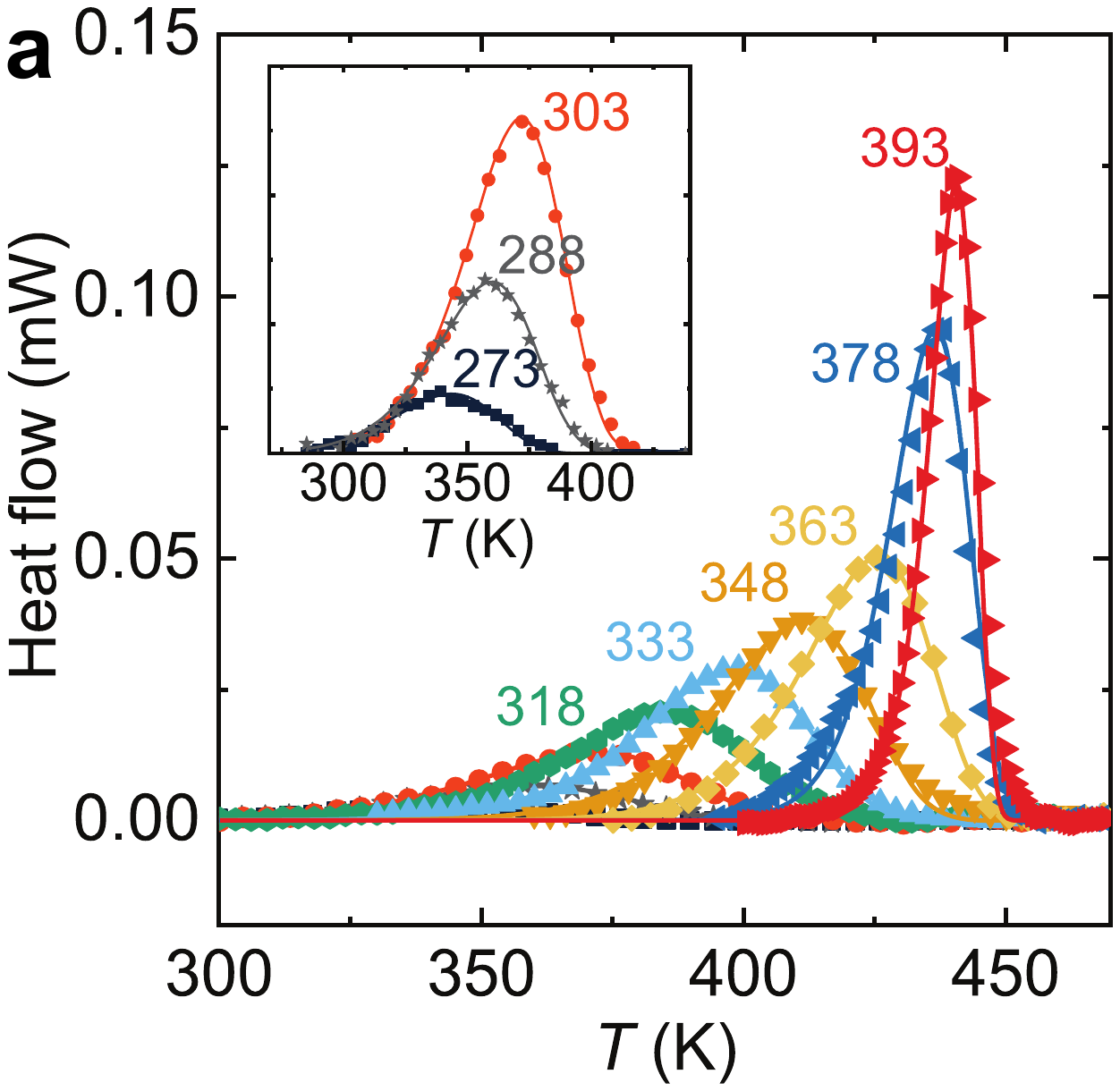}
		\includegraphics[width=0.31\linewidth]{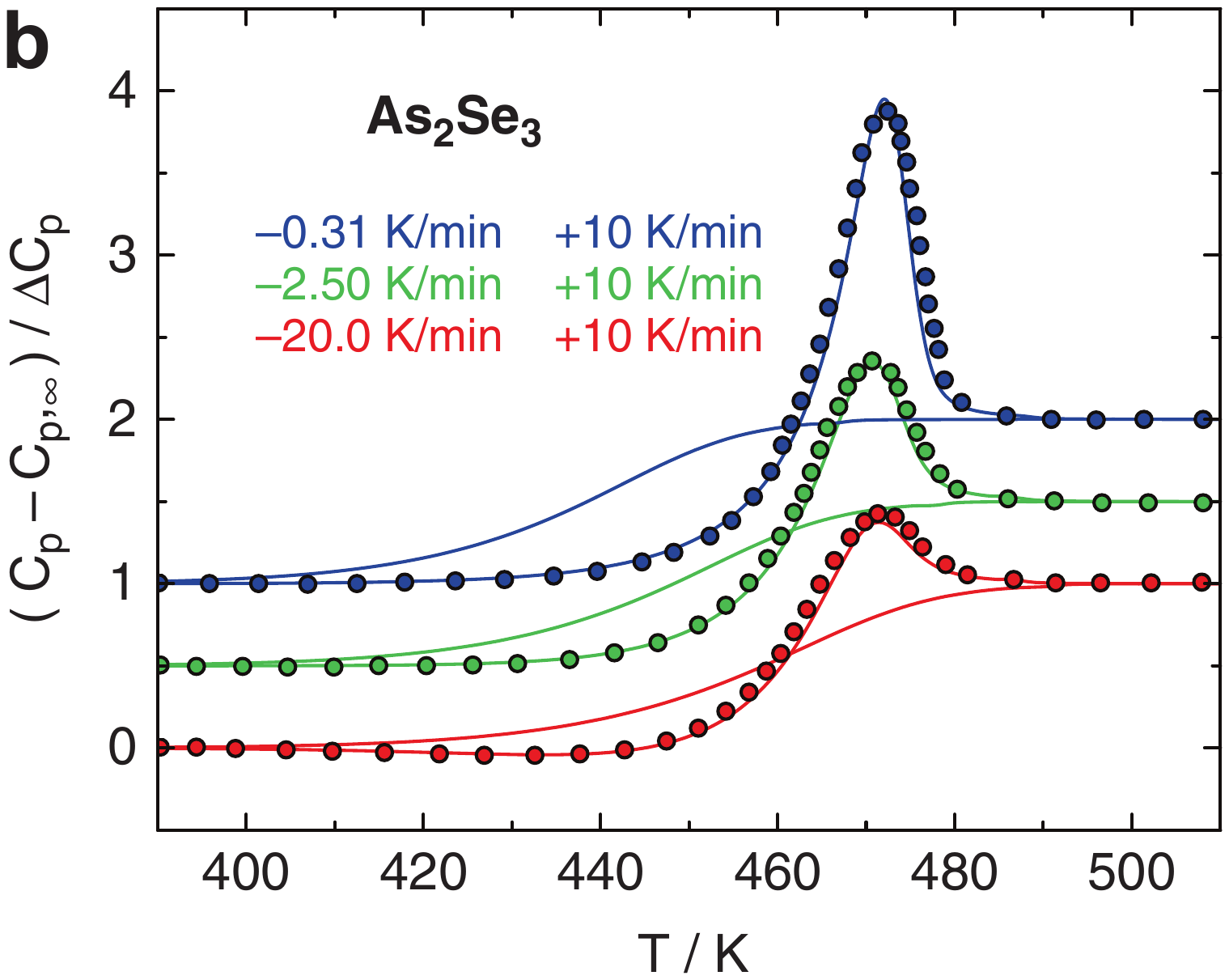}  
		\includegraphics[width=0.31\linewidth]{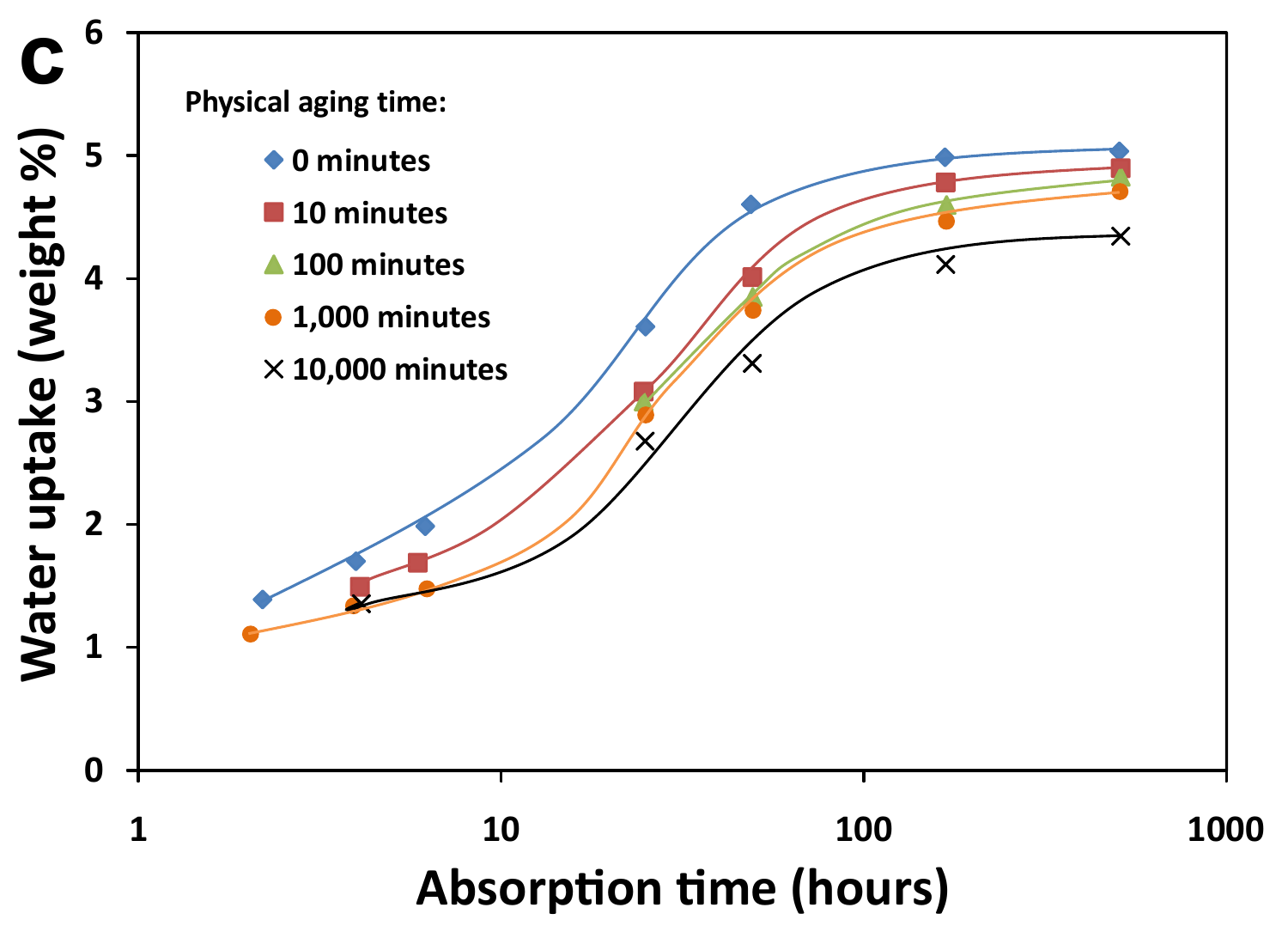}
		\includegraphics[width=0.30\linewidth]{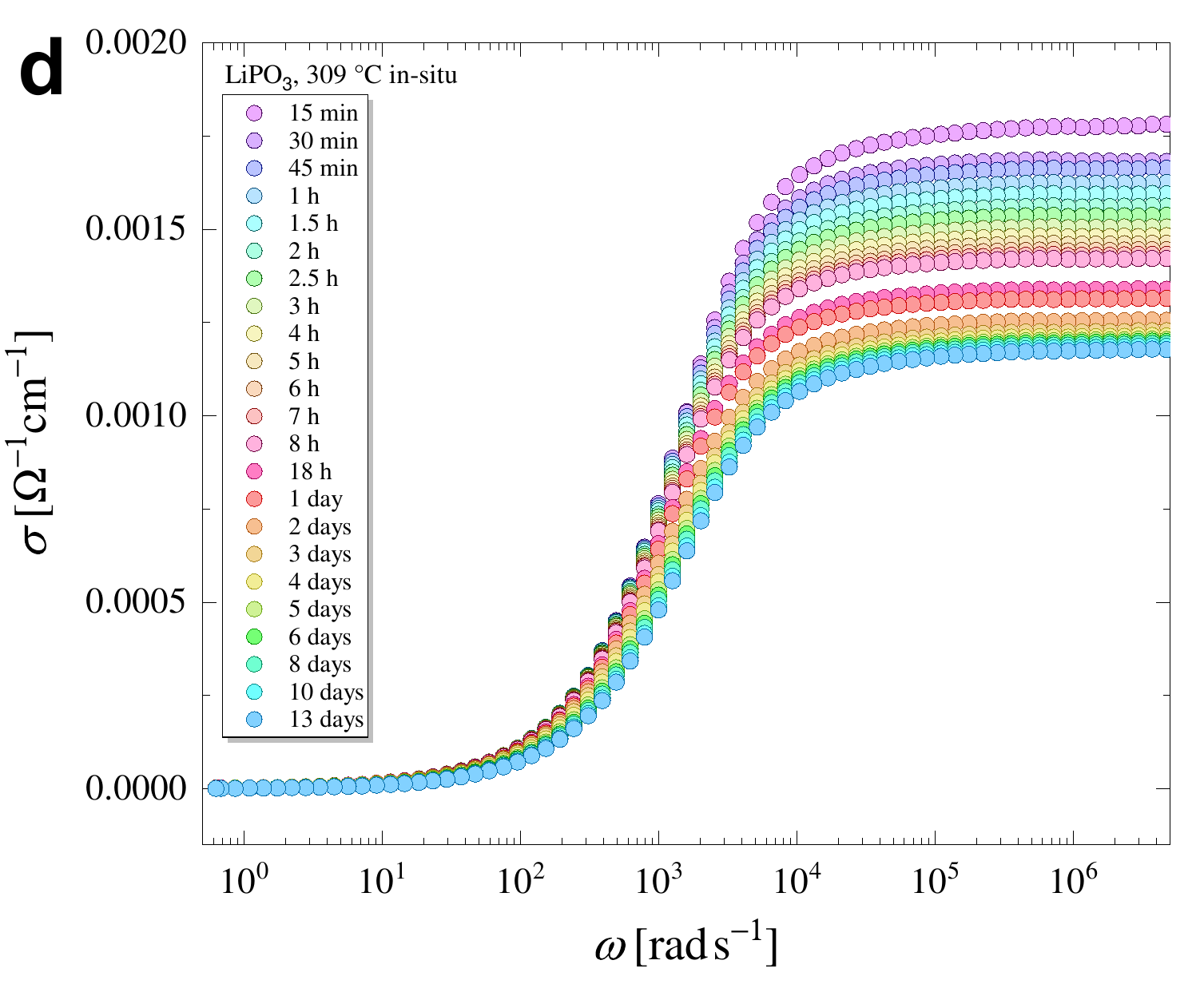} 
		\includegraphics[width=0.35\linewidth]{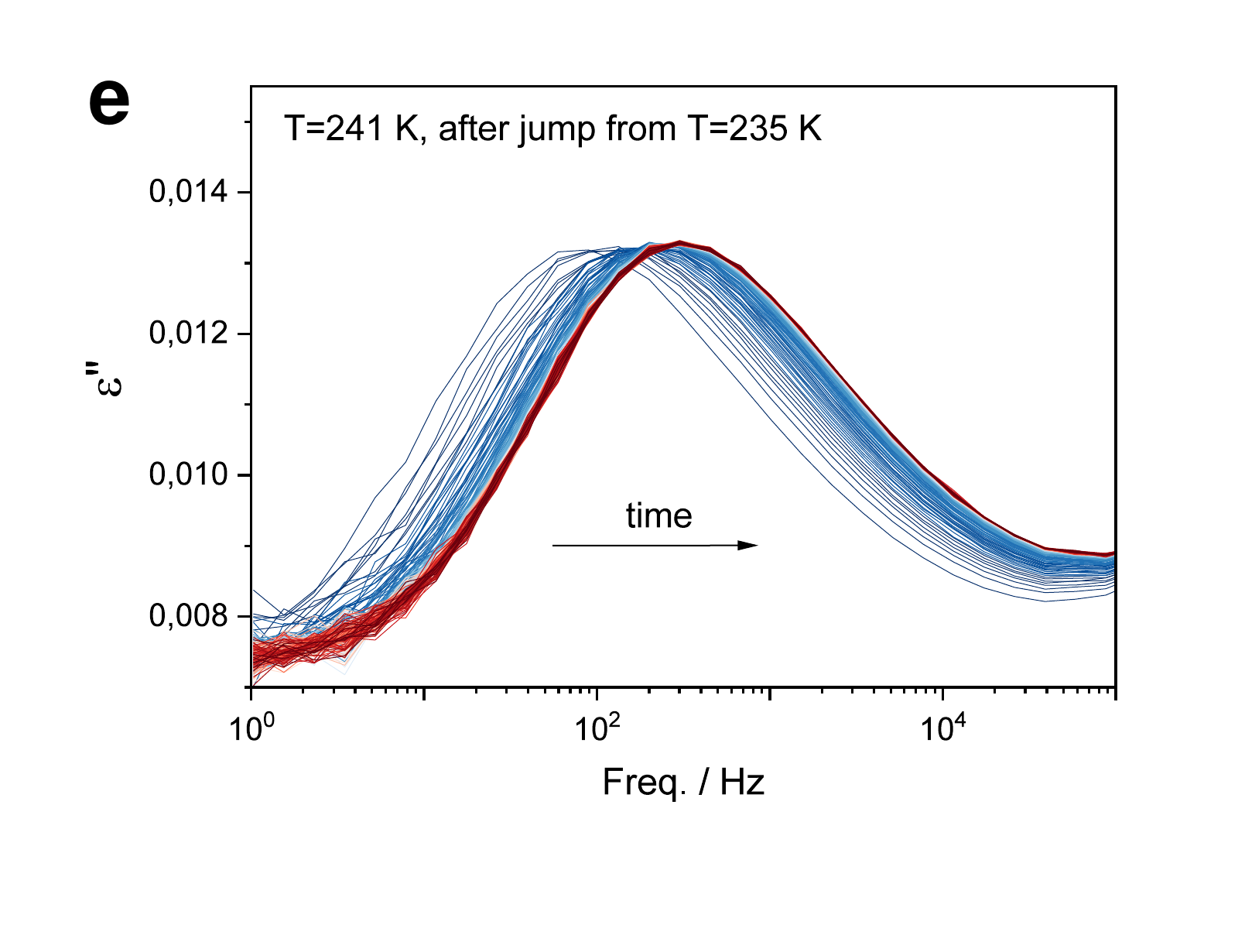}    
		\includegraphics[width=0.32\linewidth]{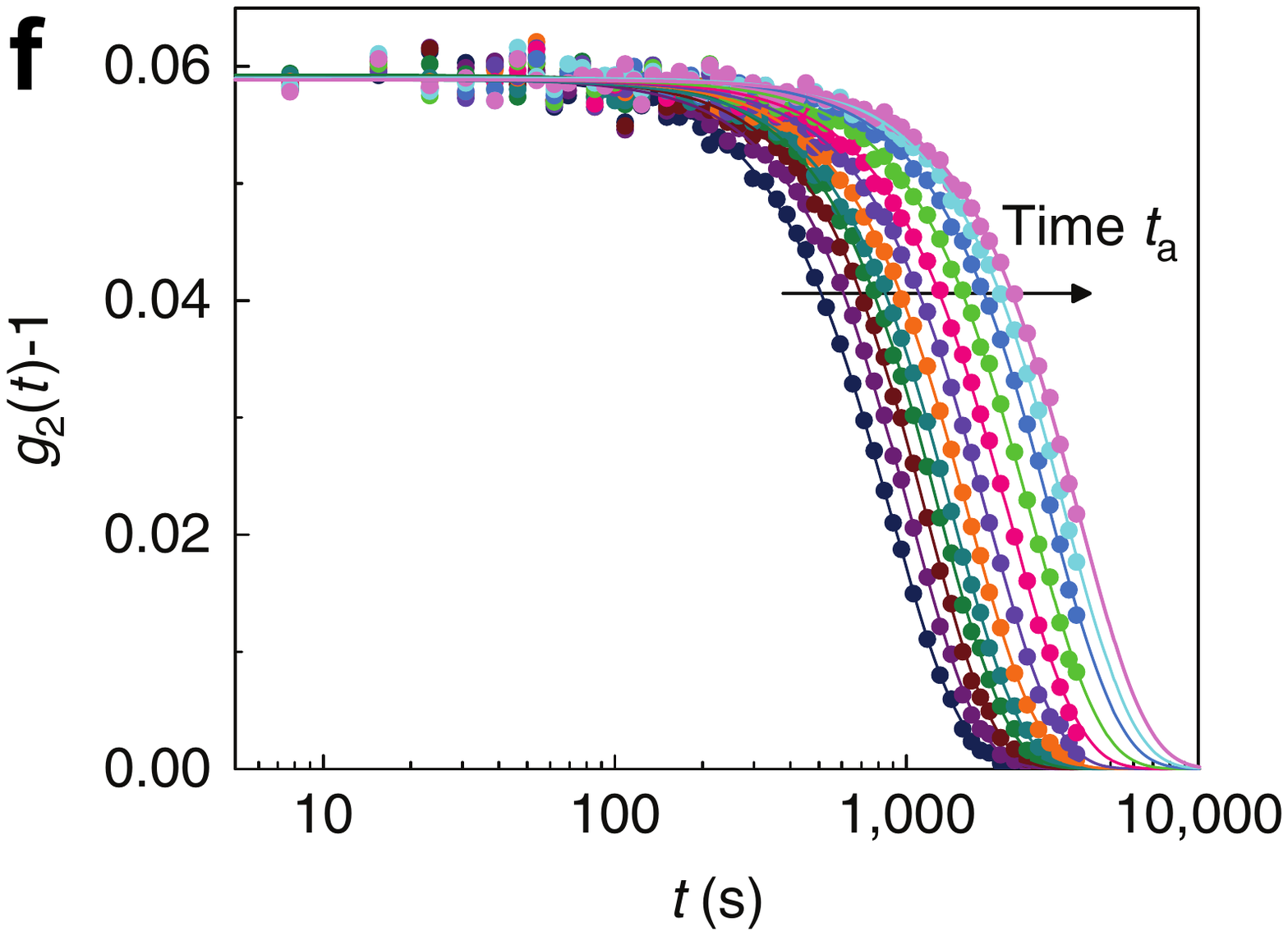}
		\caption{\protect\begin{minipage}{0.95\linewidth} \footnotesize\baselineskip=12pt
				\rightskip=0pt plus 0pt \leftskip=0pt \parfillskip=0pt plus 1fil
				Physical-aging manifestations in chemically different glasses. The figure shows data for aging following (a-b) continuous heating through the glass transition and (c-f) isothermal annealing.
				(a) AuCuAgPdSi metallic glass data for the heat flow at heating rate 1,000 K/s after annealing for 5 seconds at the indicated temperatures. Adapted with permission from Ref. \onlinecite{son23} [licensed under CC BY-NC-ND].
				(b) Specific heat of a chalcogenide glass when heated at 10 K/min after cooling through the glass transition at different rates (vertically displaced data). Adapted with permission from Ref. \onlinecite{ric11}, based on data from Ref. \onlinecite{moy76a}.
				(c) Water uptake at 98\% humidity at 40~$^\circ\mathrm{C}$ of a fully cross-linked resin after annealing for different periods of time at 140~$^\circ\mathrm{C}$. Adapted with permission from Ref. \onlinecite{ode11}, based on data from Ref. \onlinecite{kon86}.
				(d) Ion-conductivity data for a lithium-phosphate glass after annealing at 309~$^\circ\mathrm{C}$ for different periods of time. The high-frequency plateau is the DC conductivity (at low frequencies the conductivity goes to zero due to blocking electrodes). Adapted with permission from Ref. \onlinecite{lan25b}.
				(e) Dielectric loss spectra of nanopore-confined poly(phenylmethylsiloxane) at 241 K after a temperature jump from 235 K; the brown data mark the equilibrium spectrum. These experiments monitor polymer adsorption/desorption at the pore wall. Adapted with permission from Ref. \onlinecite{cha25} [licensed under CC BY 4.0].
				(f) XPCS intensity time-autocorrelation functions of a PdSiCu metallic glass rapidly quenched to 453 K and kept there for the time $t_a$, measured at the position of the first sharp diffraction peak. Adapted with permission from Refs. \onlinecite{rut17} and \onlinecite{gio16}.
			\end{minipage}\label{fig:examples}}
	\end{figure}

	\section{Physical aging fundamentals}\label{sec:fundamentals}
	
	We define ``glass'' as non-crystalline condensed matter that is not in the (meta)stable equilibrium liquid state. Since this state is always approached with time \cite{sim31}, physical aging takes place for any glass. However, aging of most real-life glasses is too slow to be observable -- cathedral windows \textit{do not} flow even over billion of years \cite{zan98} -- and for this reason most aging experiments are performed close to the glass transition temperature $T_g$. 
	
	Physical aging is best monitored by a quantity that can be rapidly and accurately measured. The latter property is important because aging-induced changes are often small. Density variations, for instance, are typically of order one per mille. Quantities monitored during aging include density \cite{kov63,spi66}, enthalpy \cite{nar71,moy76a,svo13}, mechanical moduli \cite{che78,ols98,dil04}, dc and ac electrical properties \cite{sch91a,dyr03,lun05,bru12,pal13,ric15,can21}, gas permeability \cite{hua04,smi20}, atomic-scale structural relaxation probed by XPCS \cite{rut12,boh26}, and nonlinear dielectric properties \cite{ric18}. 
	
	\Fig{fig:examples} shows examples of aging in different settings. (a) shows the heat flow of a metallic glass heated through the glass transition after annealing at various temperatures, demonstrating significant variation. Panel (b) shows specific-heat data when the chalcogenide glass former As$_2$Se$_3$ is heated after first being cooled through the glass transition at different rates. Panels (c)-(f) illustrates the generality of physical aging by showing examples of non-calorimetric aging signals with (c) giving the water uptake of a resin after various annealing times, (d) conductivity data for a phosphate glass after different periods of annealing, (e) dielectric loss data for a nano-confined polymer at different times after a temperature up jump, and (f) X-ray photon correlation spectroscopy (XPCS) data for a metallic glass quenched rapidly to 0.72 $T_g$, probed after different periods of annealing time $t_a$.
	
	In room-temperature applications, the consequences of physical aging are important in particular for polymers because compared to most other glasses, ambient temperature is here a sizable fraction of the glass transition temperature. Physical aging is important for all glasses, however, when they are formed by cooling through the glass transition. 
	
	Generally, materials production and use involve temperatures that vary in time and throughout the sample. The best way to study aging scientifically, however, is by temperature jumps starting from a well-annealed state, i.e., from the metastable equilibrium liquid, ending eventually in the equilibrium liquid state at the new temperature. One speaks of an ``intrinsic isotherm'' or an ``ideal temperature jump'' if temperature is established uniformly throughout the sample before any appreciable aging has taken place. Approaching this in experiments is challenging, but not impossible \cite{hec10,mck17}. 
	
	If the property monitored is denoted by $X(t)$ and $\Xeq(T)$ is the equilibrium value of $X$ at the temperature $T$, for a temperature jump from $T$ to $T_0$ initiated at time $t=0$ the normalized relaxation function $R(t)$ is defined by
	
	\be\label{eq:R(t)}
	R(t)
	\,=\,\frac{X(t)-\Xeq(T_0)}{\Xeq(T)-\Xeq(T_0)}\,.
	\ee
	Formally, this quantity goes from unity to zero, i.e., $R(0)=1$ and $\lim_{t\to\infty} R(t)=0$. In practice, however, the experimental finite-time resolution implies that the first part of the thermalization cannot be observed. This means that initial experimental values of $R(t)$ are below unity, and for this reason many authors prefer to normalize relaxation data by the extrapolated short-time limit of the observed relaxation function. This involves an often poorly defined extrapolation, though, and using \eq{eq:R(t)} is recommended because it is well defined whenever the equilibrium value of $X$ is known at $T$ and $T_0$.
	
	We proceed to summarize the four most important characteristics of physical aging \cite{maz77,str77,kov79,brawer,scherer,hod95,hut95,avr96,che07,ode11,pal13,dyr13b,mic16,mck17,roth,mauro,mor21,ber23,cha24a,pab25,ama26,lan26,pyt26}. These are common to all glasses, i.e., apply for covalently bonded classical oxide and chalcogenide glasses, polymers, metallic glasses, ionic glasses, glasses formed from organic molecules, nanoconfined glasses, etc, and the features listed below are also observed in computer simulations of aging glasses.

	\begin{figure}[ht!]
		\centering
		\includegraphics[width=0.3\linewidth]{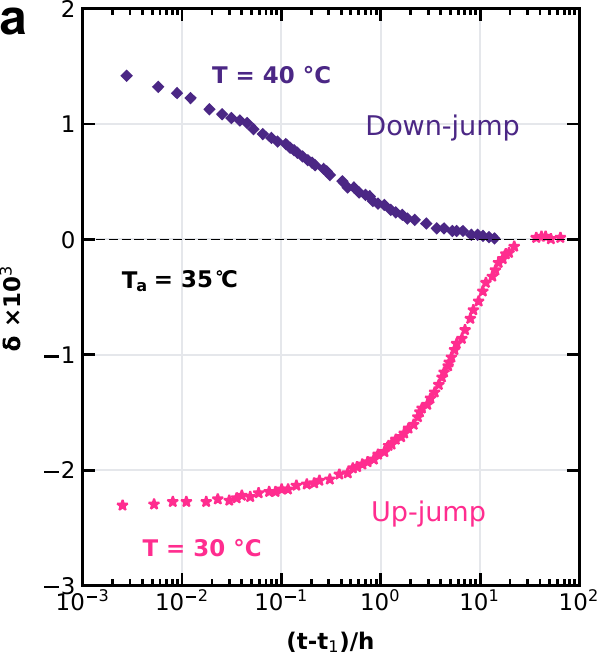}
		\includegraphics[width=0.4\linewidth]{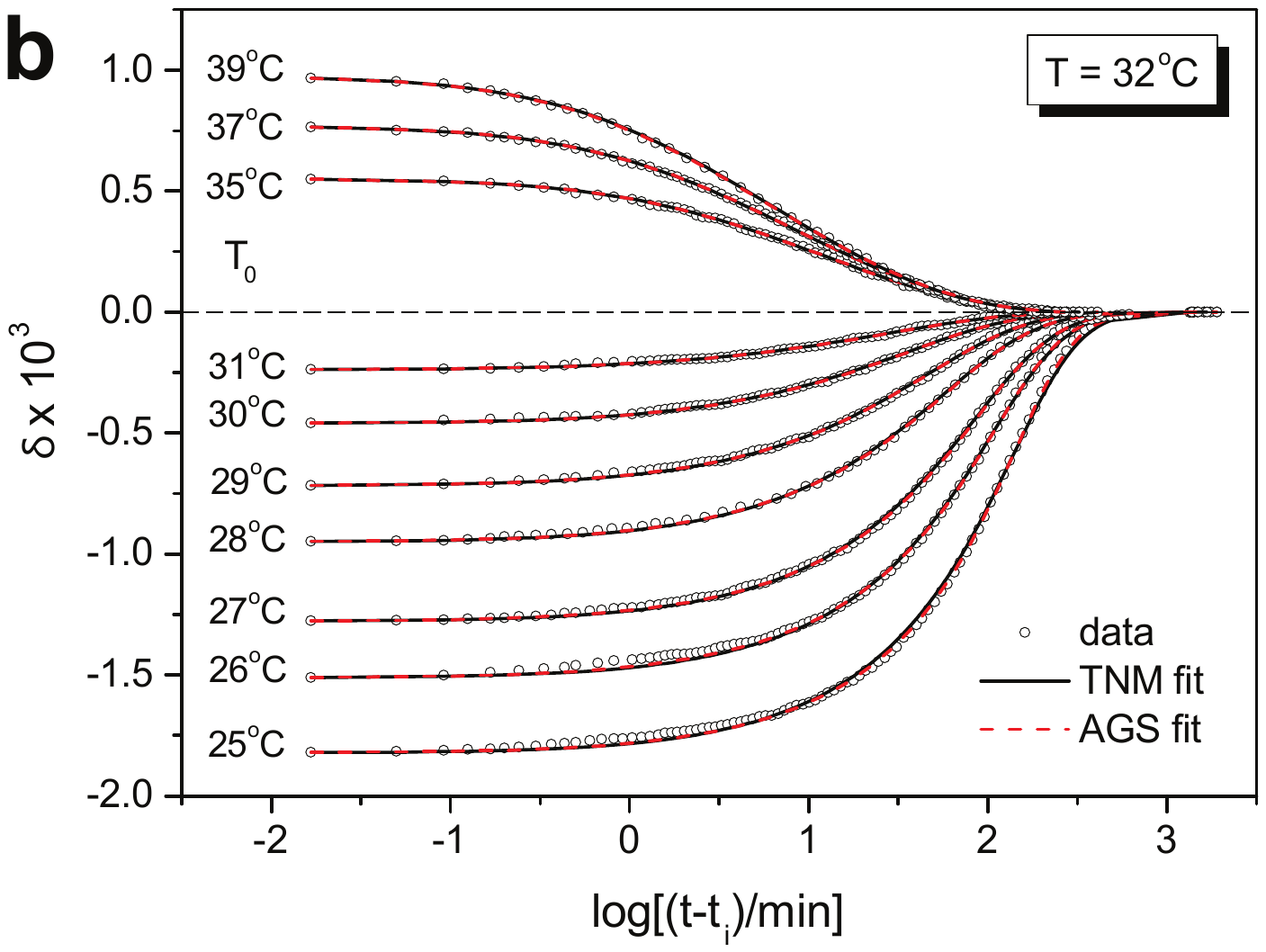}
		\includegraphics[width=0.4\linewidth]{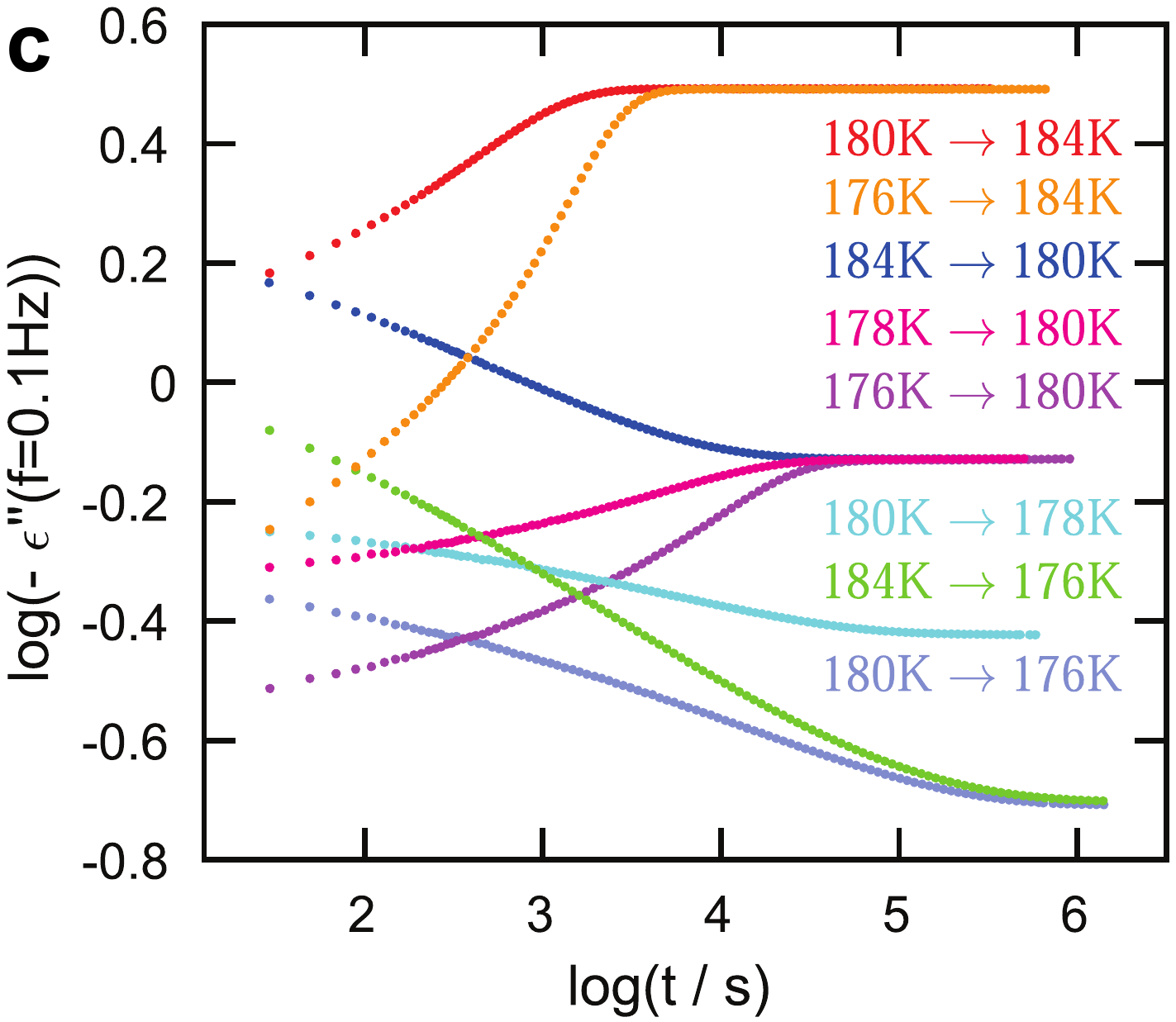}
		\includegraphics[width=0.3\linewidth]{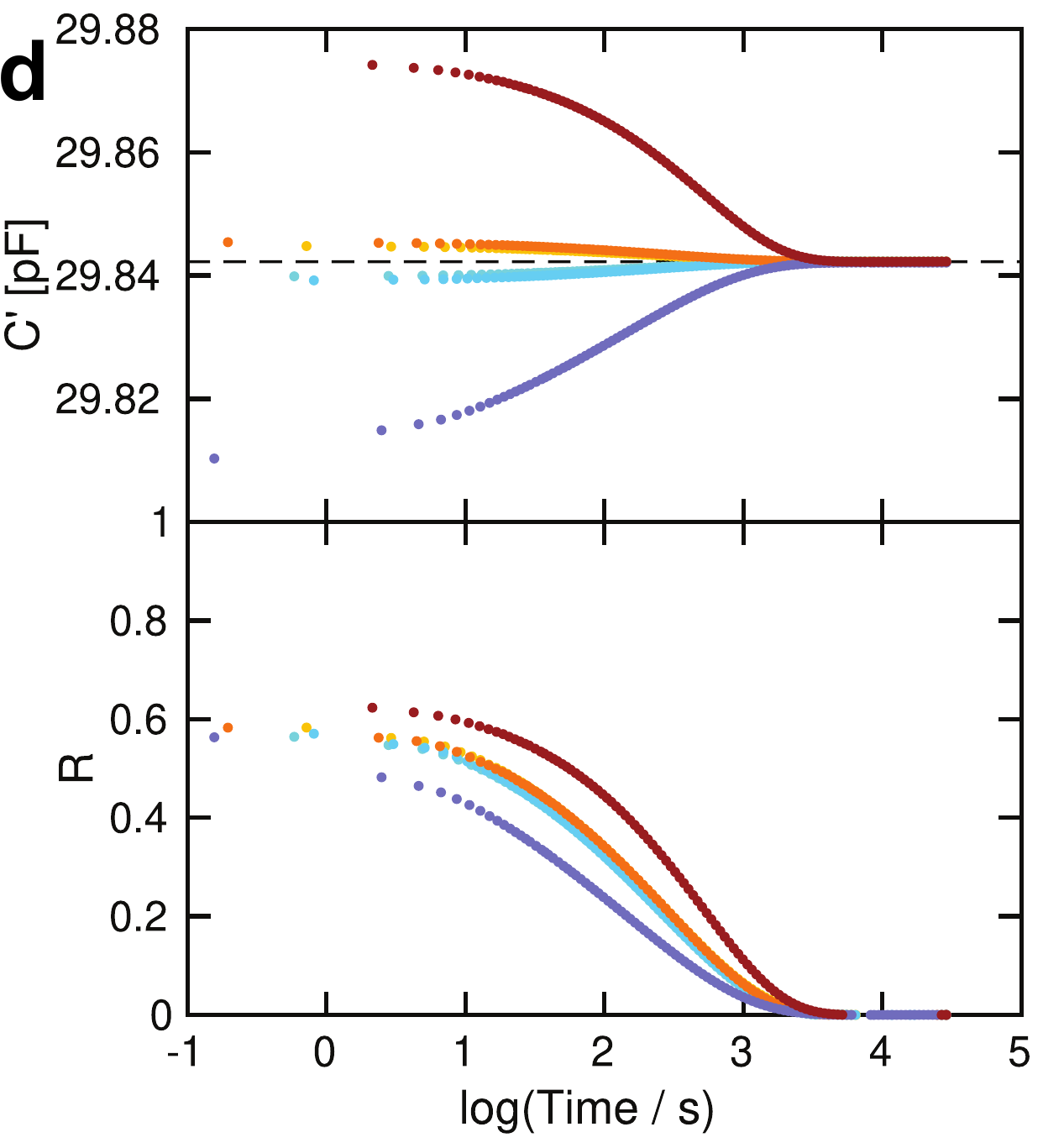}    
		\caption{\protect\begin{minipage}{0.95\linewidth} \footnotesize\baselineskip=12pt
				\rightskip=0pt plus 0pt \leftskip=0pt \parfillskip=0pt plus 1fil
				Nonlinearity of physical aging after a temperature jump, manifested as an ``asymmetry of approach'' with down jumps being faster and more stretched than up jumps to the same temperature \cite{kov63,scherer,mck17,roth}.
				(a) Relative volume change $\delta$ of poly(vinyl acetate) as a function of time following jumps from 30~$^\circ\mathrm{C}$ and 40~$^\circ\mathrm{C}$ to 35~$^\circ\mathrm{C}$. Replotted as in Ref. \onlinecite{mck17}, based on data from Ref. \onlinecite{kov63}. 
				(b) Relative volume change $\delta$ of a-Se for down and up jumps to $T=32$~$^\circ\mathrm{C}$ from equilibrium at different initial temperatures $T_0$. Adapted with permission from Ref. \onlinecite{mal09}. 
				(c) Temperature-jump data for glycerol where the quantity monitored is the dielectric loss at 0.1 Hz. Adapted with permission from Ref. \onlinecite{roe19}.
				(d) Upper panel: Real part of the capacitance of squalane at 10 kHz after up and down jumps to T=167.73 K of magnitude 1.65 K (blue-purple and brownish) and of 0.12 K (light blue and orange). 
				Lower panel: Normalized relaxation functions, $R(t)$. The two small jumps have almost identical $R(t)$, demonstrating the existence of a linear limit of physical aging. Adapted with permission from Ref. \onlinecite{nis20}.
			\end{minipage}\label{fig:nonlin}}
	\end{figure}

	\begin{itemize}
		\item \textit{Aging is usually highly nonlinear}\\
		
		The \textit{linear response} of a quantity $X$ upon a temperature variation around the reference temperature $T_0$ is conveniently described by a Stieltjes integral, 
		
		\be\label{eq:linresp}
		\Delta X(t)
		\,=\,\int_{-\infty}^t \phi(t-t')\,\delta T(t')\,.
		\ee
		Here $\Delta X(t)\equiv X(t) - \Xeq(T_0)$, $\phi$ is the so-called memory kernel, and $\delta T(t')$ is the temperature change at an infinitesimal part of the temperature history parametrized by $t'$ (by substituting $\delta T(t')=(dT/dt')dt'$ the integral is converted into a perhaps more familiar form). Causality, i.e., the fact that cause must precede effect, is ensured by the upper limit of integration being $t$. Time-translational invariance is ensured by the effect on $X(t)$ of a temperature change at $t'$ depending only on the time difference $t-t'$. 
		
		\Fig{fig:nonlin}(a) shows historical data for the relative volume change of a polymer following up and down jumps to the annealing temperature $T_a=$35~$^\circ\mathrm{C}$ [in the figures reproduced below from other publications, the annealing temperature is variously termed $T_a$, $T$, $T_e$, $T_1$, $T_b$]. Panel (b) shows similar data for pure selenium for jumps from ten different temperatures to 32~$^\circ\mathrm{C}$. If aging were described by \eq{eq:linresp}, for each substance the curves would have the same shape, which clearly is not the case. Instead, aging following a down jump in temperature is significantly faster and more ``stretched'' than for an up jump to the same temperature. This is evident from all four panels of \fig{fig:nonlin}, which in (c) shows low-frequency dielectric-loss data for glycerol. High-frequency capacitance aging data are shown for squalane in the upper panel of \fig{fig:nonlin}(d) for two moderate (1.65 K) and two small (0.12 K) jumps to the same temperature. The lower panel shows the same data converted into normalized relaxation functions by \eq{eq:R(t)}.
		
		\item \textit{Aging has a linear limit}
		
		\Fig{fig:nonlin} shows that even for temperature variations of just a few percent, aging is highly nonlinear. Nevertheless, on general grounds one expects that for a sufficiently small temperature variation, aging is well described by linear-response theory (\eq{eq:linresp}). This is indeed the case, although it should be noted that performing aging experiments for very small temperature variations is experimentally challenging \cite{hec10,rie22,mid22}. Data illustrating the existence of a linear limit of aging are given in \fig{fig:nonlin}(d), showing in the lower panel that the two normalized relaxation functions of 0.12 K magnitude up and down jumps are almost identical, i.e., a linear regime is approached.
		
		As we shall see, the existence of a linear limit provides an important input to the modeling; it also puts aging induced by tiny temperature variations in the same category as other linear-response phenomena like dielectric relaxation, electrical conductivity, dynamic shear and bulk moduli, frequency-dependent specific heat, etc. A notable difference, however, is that while the latter observables generally have a large range of linearity, aging is as mentioned only linear to a good approximation for very small temperature variations.
		
		\item \textit{Aging is nonexponential in time}
		
		The normalized relaxation functions of aging following temperature jumps are rarely, if ever exponential \cite{maz77,scherer,mck17,roth,mauro,mal24}. Relaxation function data are much better fitted by a stretched exponential, $R(t)=A\exp(-(t/\tau)^\beta)$, in which $A<1$ is a constant, $\tau$ is a characteristic time depending on both the initial and the final temperature, and $\beta>0$ is the ``stretching exponent'' \cite{moy76a,maz77,scherer}. In the linear limit of aging, $\beta<1$ as for other linear-response function. Large temperature up jumps can in some cases be described by $\beta>1$ \cite{wu18,gin24,she26}, but it is important to note that the stretched exponential function not always provides a good fit to aging data \cite{str77,nis20,rie24}.

		\begin{figure}[ht!]
			\centering
			\includegraphics[width=0.29\linewidth]{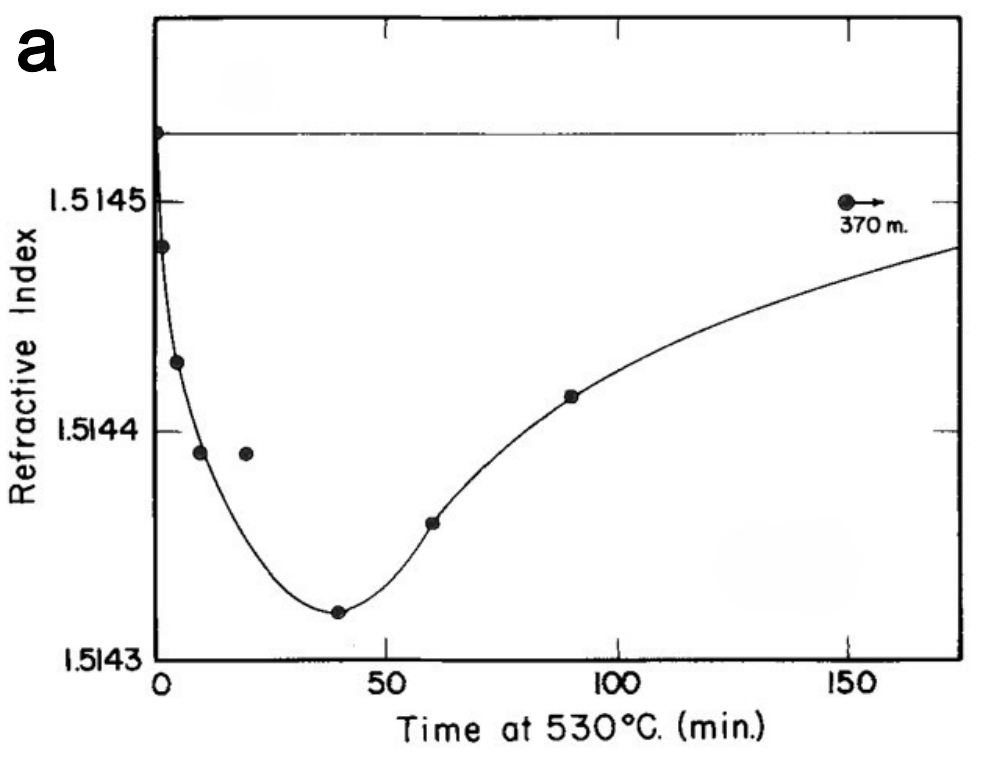}
			\includegraphics[width=0.35\linewidth]{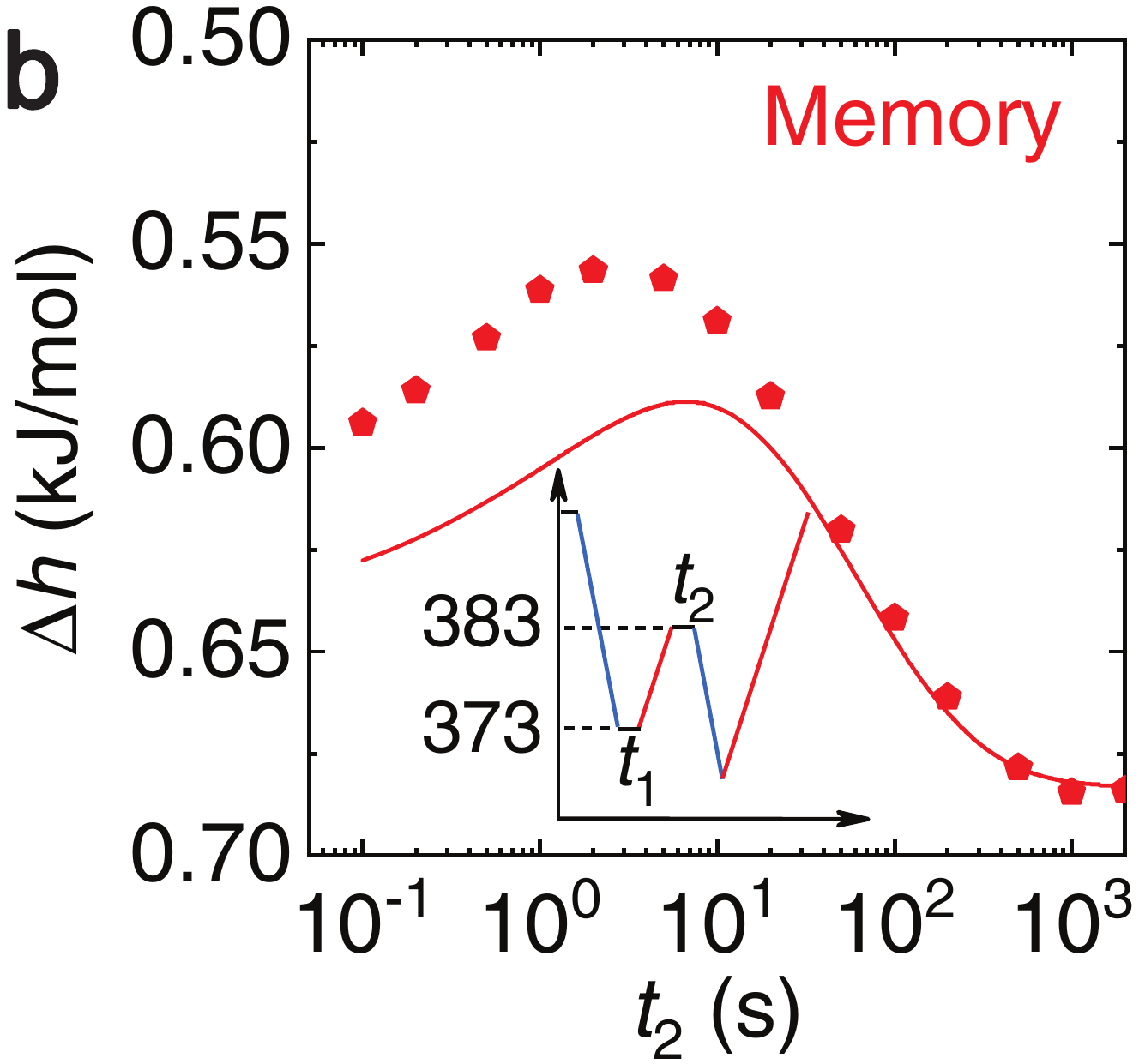}
			\includegraphics[width=0.28\linewidth]{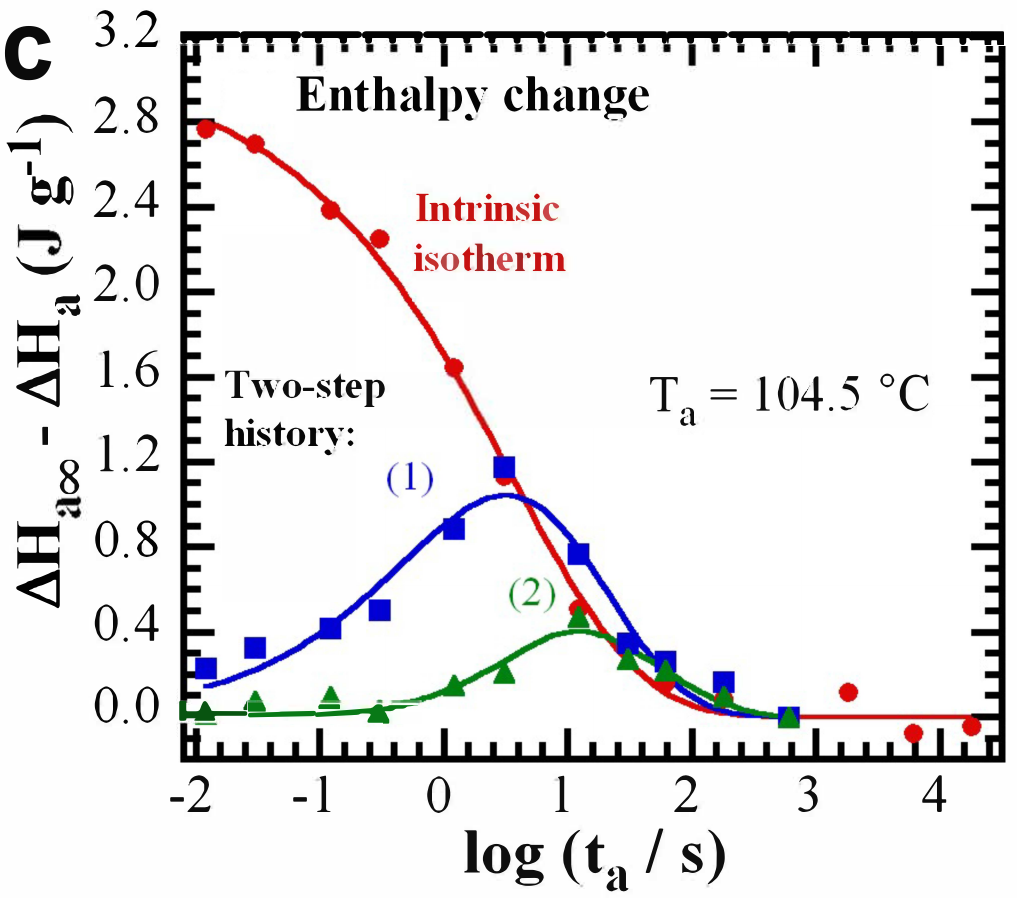}
			\caption{\protect\begin{minipage}{0.95\linewidth} \footnotesize\baselineskip=12pt
					\rightskip=0pt plus 0pt \leftskip=0pt \parfillskip=0pt plus 1fil
					The Ritland-Kovacs memory (crossover) effect. 
					(a) Refractive index of a borosilicate crown optical glass monitored at 530~$^\circ\mathrm{C}$, after being first annealed at a lower temperature such that when heated to 530~$^\circ\mathrm{C}$, the refractive index has its equilibrium value (horizontal line). The non-monotonic behavior demonstrates the existence of a memory. Adapted with permission from Ritland's 1956 paper Ref. \onlinecite{rit56}.
					(b) Enthalpy change of a gold-based metallic glass annealed at 383 K for the time $t_2$ after first being annealed at 373 K for $t_1=$ 50 seconds (inset). The non-monotonic behavior demonstrates the existence of a memory. Adapted with permission from Ref. \onlinecite{son20}. 
					(c) Enthalpy departure from equilibrium at 104.5~$^\circ\mathrm{C}$ as a function of annealing time for a polystyrene sample first annealed (1) at 80.5~$^\circ\mathrm{C}$ for 13 minutes (blue) and (2) at 100.5~$^\circ\mathrm{C}$ for 1 minute (green). The red curve gives data obtained by rapidly heating from 30~$^\circ\mathrm{C}$ to 104.5~$^\circ\mathrm{C}$. Adapted with permission from Ref. \onlinecite{lop16}.
				\end{minipage}\label{fig:memory}}
		\end{figure}

		\item \textit{Aging exhibits memory effects}
		
		Suppose a thermal protocol is terminated at the temperature at which the measured quantity $X$ has its equilibrium value. An obvious expectation would then be that if temperature is subsequently kept constant, $X$ does not change. That is virtually never observed, however \cite{rit56,kov63,scherer,mck17,roth}. \Fig{fig:memory} shows examples of the so-called ``Ritland-Kovacs memory effect''. In (a) the system is kept at the temperature at which the refractive index has its equilibrium value (530~$^\circ\mathrm{C}$). If no memory of the previous thermal history were present, the refractive index would stay at this value marked by the horizontal line. Other examples of memory are given in (b) and (c) showing data for, respectively, a metallic glass and a polymer.
		
		In the linear limit of physical aging the existence of a memory is not surprising. Thus the standard linear-response description \eq{eq:linresp} involves the memory kernel $\phi(t-t')$, and only when $\phi$ is an exponential function is there no memory (compare the convolution-integral solution of the differential equation \eq{eq:exp_eq} below applied to a temperature jump). Exponential memory functions are virtually never observed in the linear-response of glass-forming liquids, with the dielectric response of supercooled monoalcohols as a notable exception \cite{boh14a,boh25}.
		
	\end{itemize}

	\section{Early approaches to the description of physical aging}\label{sec:early}
	
	Dynamical phenomena are modeled by differential equations throughout science and engineering. In physics, fundamental descriptions like the Hamiltonian equations of mechanics, the two dynamic Maxwell equations of electromagnetism, or the Schrodinger equation of quantum mechanics, can all be written to have a first-order time derivative on the left-hand side. It is obvious also to model aging by a differential equation \cite{too46,bou09,zac26}. 
	
	For a system subjected to a varying temperature $T(t)$, a differential equation describing the physical aging of the quantity $X$ is $\dot{X}(t)=F(X(t),T(t))$. The simplest realization of this involves an exponential decay toward equilibrium,
	
	\be\label{eq:exp_eq}
	\dot{X}(t)
	\,=\,-\,\frac{X(t)-\Xeq(T(t))}{\tau}\,,
	\ee
	but this cannot reproduce the nonlinearity of aging. A more appropriate approach is to assume that the relaxation time $\tau$ depends on $X$ and $T$, i.e., $\tau=\tau(X,T)$. This yields a nonlinear description with the property that how fast equilibrium is approached is controlled by the \textit{state} of the system and the temperature. 
	
	Such an extension of \eq{eq:exp_eq} was arrived at long ago in terms of the so-called \textit{fictive temperature} $T_f$ \cite{too31,too46,moy76a,brawer,maz83,scherer,hod94}. The assumption is that the glass has the structure of the equilibrium metastable liquid at the temperature $T_f$. When a glass is formed by cooling through the glass transition, $T_f$ is the temperature at which the structure freezes: $T_f=T_g$. As the glass subsequently ages, $T_f$ decreases. The fictive temperature is characterized \cite{mauro} by: 1) The difference $T_f-T$ quantifies the degree of deviation from equilibrium; 2) a quickly cooled glass leads to a higher $T_f$; 3) if $T$ is kept constant, then $T_f\to T$ as the metastable liquid state is approached. An equivalent way of defining $T_f$ is as ``that temperature from which the glass must be rapidly quenched to produce its particular structural state'' \cite{gar70}. Representing $X$ by $T_f$, the following expression for the $\tau$ in \eq{eq:exp_eq} was proposed by Tool in 1946 \cite{too46},
	
	\be\label{eq:tool}
	\tau
	\,=\,\tau_0\, e^{-A_1 T-A_2T_f}\,.
	\ee
	
	The fictive-temperature concept is based on the assumption that all structural characteristics of a glass are identical to those of the equilibrium metastable liquid at some temperature. This implies that aging must seize if the temperature is changed to $T_f$, i.e., that there is no Ritland-Kovacs memory effect. Indeed, the title of Ritland's ground-breaking 1956 paper reporting memory in aging was ``Limitations of the fictive temperature concept'' \cite{rit56}. Thus even when \eq{eq:exp_eq} is extended by assuming the existence of the additional variable $T_f$ reflecting the glass structure, the differential equation is still too simplistic. A further complication is that, if one takes the linear limit of \eq{eq:exp_eq} via a Taylor expansion leading to $\dot{X}=-(X-\Xeq(T_0))/\tau + ...$ in which $T_0$ is the reference temperature and $\tau$ is constant, a simple exponential linear aging response is arrived at. This contradicts observations of linear aging \cite{rie22}.
	
	\begin{figure}[ht!]
		\centering
		\includegraphics[width=0.32\linewidth]{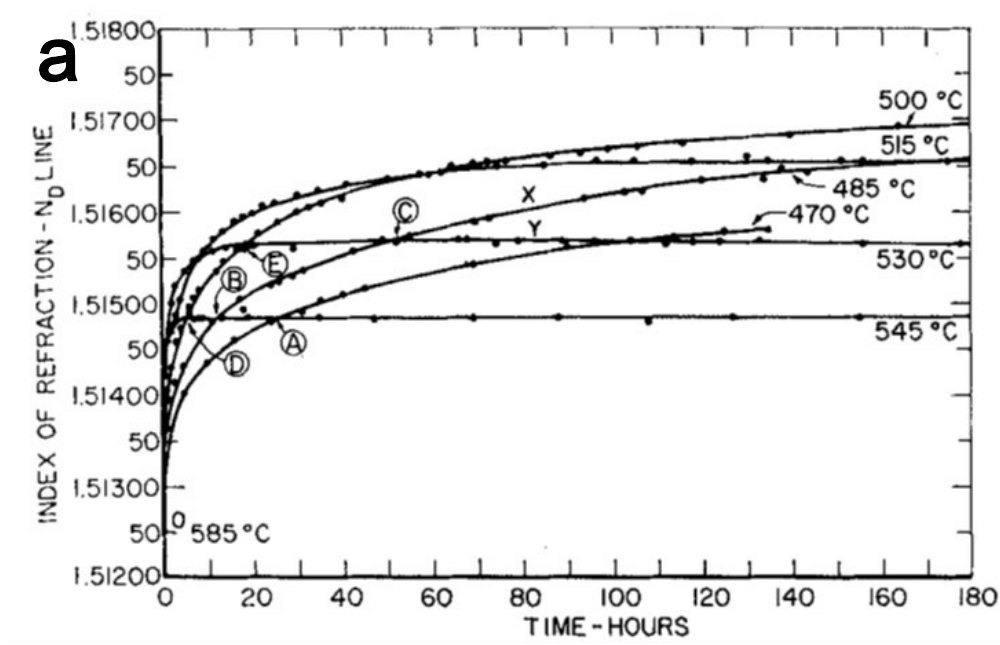}
		\includegraphics[width=0.4\linewidth]{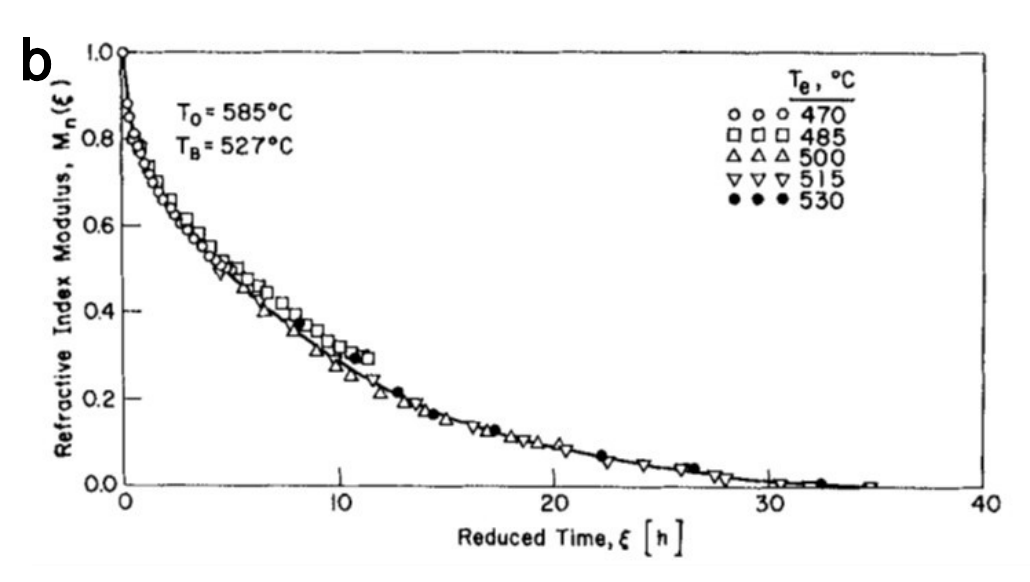}
		\includegraphics[width=0.18\linewidth]{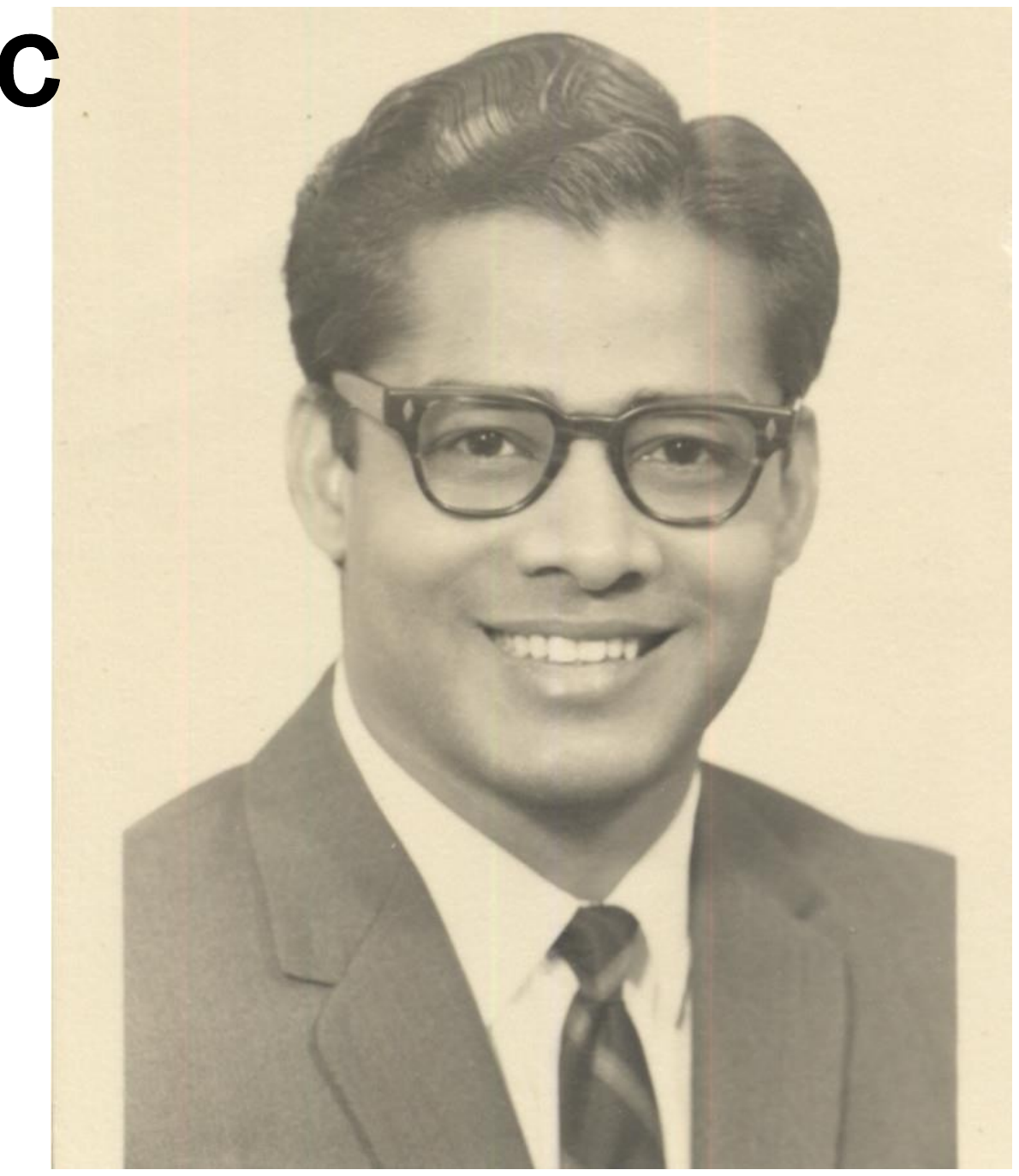}   
		\caption{\protect\begin{minipage}{0.95\linewidth} \footnotesize\baselineskip=12pt
				\rightskip=0pt plus 0pt \leftskip=0pt \parfillskip=0pt plus 1fil
				The first material-time analysis of physical aging data.
				(a) Refractive index of a borosilicate crown glass for temperature down jumps to the temperatures indicated, after the system first was equilibrated at 585~$^\circ\mathrm{C}$. Adapted with permission from Narayanaswamy's 1971 paper \cite{nar71}, based on data from Ref. \onlinecite{spi66}.
				(b) The corresponding normalized relaxation functions as functions of the material (``reduced'') time evaluated from the aging-rate expression \eq{eq:nar_gamma}. The good data collapse validates the material-time approach. Adapted with permission from Ref. \onlinecite{nar71}.
				(c) Narayanaswamy portrait photo (1967). Courtesy of O. S. Narayanaswamy. 
			\end{minipage}\label{fig:swamy}}
	\end{figure}

	\section{Narayanaswamy's 1971 breakthrough}\label{sec:Nar}
	
	The situation around 1970 as outlined above may be summarized as follows: Physical aging is generally highly nonlinear, it involves a memory of the past thermodynamic history, a distribution of relaxation times is needed in the description to have a realistic linear limit, and a simple differential equation cannot describe aging. There seemed to be little chance of arriving at an intuitive description, but in 1971 Narayanaswamy proposed a novel approach based on a conceptually simple idea. Instead of starting from the fact that aging is nonlinear, he introduced into the linear-response limit of aging a flexible time variable $\xi=\xi(t)$, nowadays termed the \textit{material time} \cite{nar71,scherer}, in terms of which \eq{eq:linresp} is modified to
	
	\be\label{eq:TN}
	\Delta X(\xi)
	\,=\,\int_{-\infty}^{\xi} \phi(\xi-\xi')\,\delta T(\xi')\,.
	\ee
	This builds in the Ritland-Kovacs memory effect from the outset. Moreover, \eq{eq:TN} approaches a linear limit when the system is very close to equilibrium and the material time becomes proportional to the laboratory time. In Narayanaswamy's theory the non-linearity of aging derives exclusively from the fact that the material time generally is not proportional to time. The material time may be thought of as the time on an ``inner clock'', which for a down jump in temperature ticks more and more slowly until the system eventually comes close to equilibrium and the clock rate stabilizes (for an up jump the clock speeds up) \cite{nar71,maz77,scherer,dyr15,per22}.
	
	The \textit{aging rate} $\gamma$ is defined by
	
	\be\label{eq:aging_rate}
	\gamma = \frac{d\xi}{dt}\,.
	\ee
	By quantifying how fast the inner clock ticks, $\gamma$ is the fundamental quantity in any material-time theory of aging \cite{hec10,hec19}. In thermal equilibrium, $\gamma$ is constant in time and proportional to the inverse of the average main ($\alpha$) relaxation time; in fact, physical aging is often characterized by $\tau\equiv 1/\gamma$ termed the non-equilibrium relaxation time or just the relaxation time \cite{moy76a,maz77}.
	
	Narayanaswamy retained the fictive-temperature concept and proposed that $T_f$ controls the aging rate according to the following expression (in modern notation):
	
	\be\label{eq:nar_gamma}
	\gamma
	\,=\,\gamma_0\,\exp\left(-x\frac{\Delta H}{k_BT}-(1-x)\frac{\Delta H}{k_BT_f}\right)\,.
	\ee
	Here $\gamma_0$ is an aging-rate prefactor, $\Delta H$ an activation enthalpy, $k_B$ Boltzmann's constant, and $0<x<1$. Two figures from Narayanaswamy's 1971 paper \cite{nar71} are reproduced in \fig{fig:swamy}. Panel (a) shows refractive-index data after temperature jumps and (b) plots the corresponding normalized relaxation functions as functions of the material time defined via \eq{eq:aging_rate} and \eq{eq:nar_gamma}. The data collapse in (b) validates the material-time approach. Nowadays, \eq{eq:nar_gamma} is often used in combination with a stretched exponential memory function under the name TNM (Tool-Narayanaswamy-Moynihan) or just TN formalism \cite{ang00,hod08,mal26}, which is widely used because it is fairly simple and fits data well \cite{maz77,scherer,mck17,roth,mauro}. 
	
	Narayanaswamy's 1971 paper built on an idea that can be traced back to earlier material-time-type descriptions of shear relaxation in viscoelastic materials \cite{hop58,sch69}. These descriptions are able to rationalize, for instance, the fact that a large and rapid shear deformation leads to rejuvenation \cite{hop58,lus96,lee10,ber24}, which is understood as an effect of a speed up of the inner clock during the deformation. Narayanaswamy's leap to describe thermal relaxation in the same way represents a profound insight, which has permanently altered the field of physical aging.
	
	An alternative approach was suggested in 1979 by Kovacs, Aklonis, Hutchinson, and Ramos (KAHR) \cite{kov79}. These authors considered polymer aging rather than the oxide-glass aging studied by Narayanaswamy, but the physics is the same. KAHR adopted a multi-parameter approach based on the conception of several fictive temperatures, each of which upon a temperature jump is subject to an exponential decay. This sounds quite involved compared to \eq{eq:TN}, but the TN and KAHR descriptions are mathematically equivalent if the fictive-temperature decay rates all change in the same way with $T$ and $X$ \cite{scherer}.
	
	To summarize, the introduction of a material time allows for a conceptually simple description of physical aging that reproduces the four fundamental features listed in \Sect{sec:fundamentals}: Aging is \textit{nonlinear} whenever the material time is not proportional to time, which applies generally except very close to equilibrium where aging becomes \textit{linear}. Moreover, if $\phi$ in \eq{eq:TN} is different from a simple exponential function, aging is \textit{non-exponential} and exhibits the Ritland-Kovacs \textit{memory} effect (as typical linear-response theory).

	\begin{figure}[ht!]
		\centering
		\includegraphics[width=0.46\linewidth]{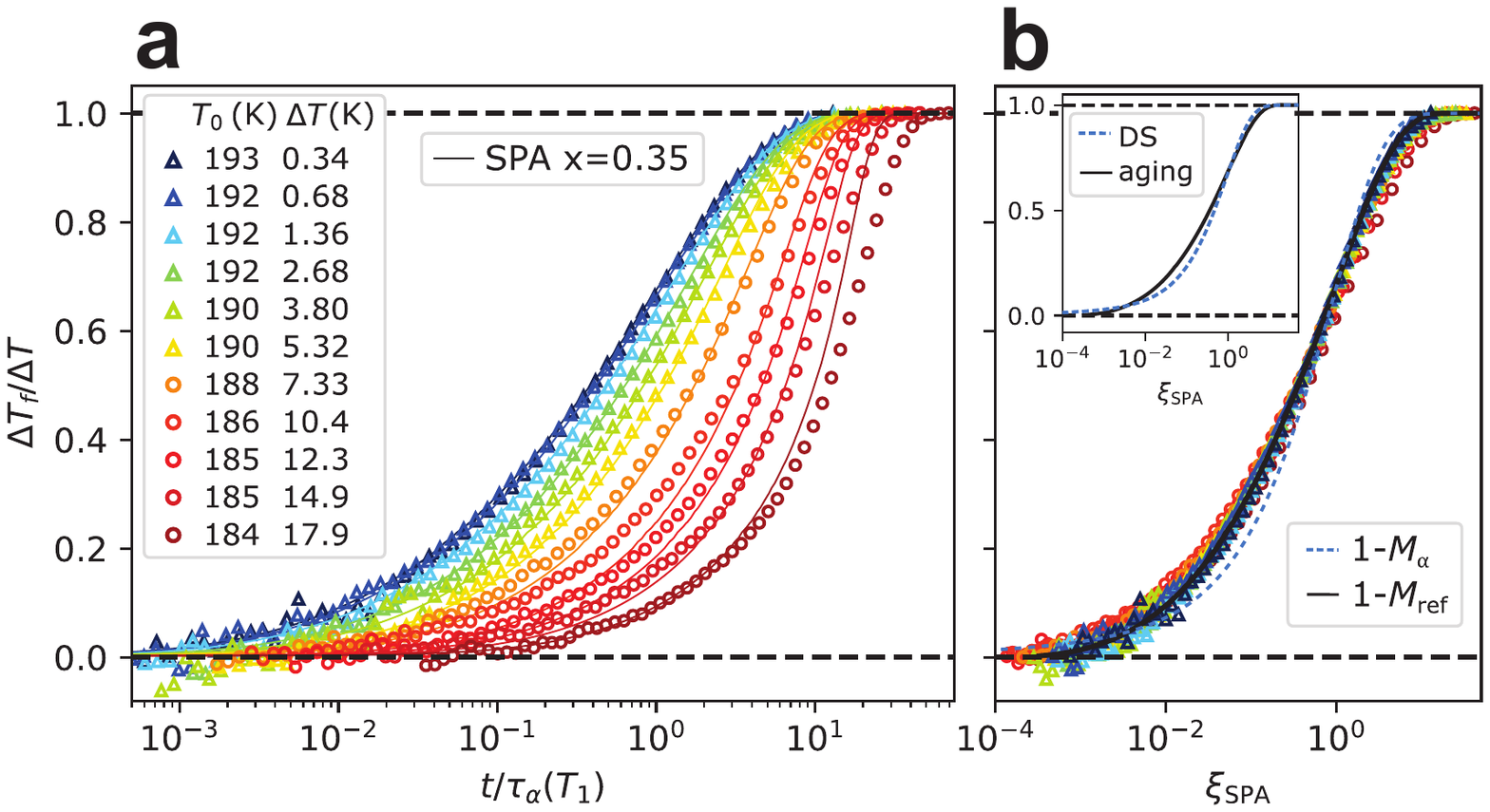}\\
		\includegraphics[width=0.66\linewidth]{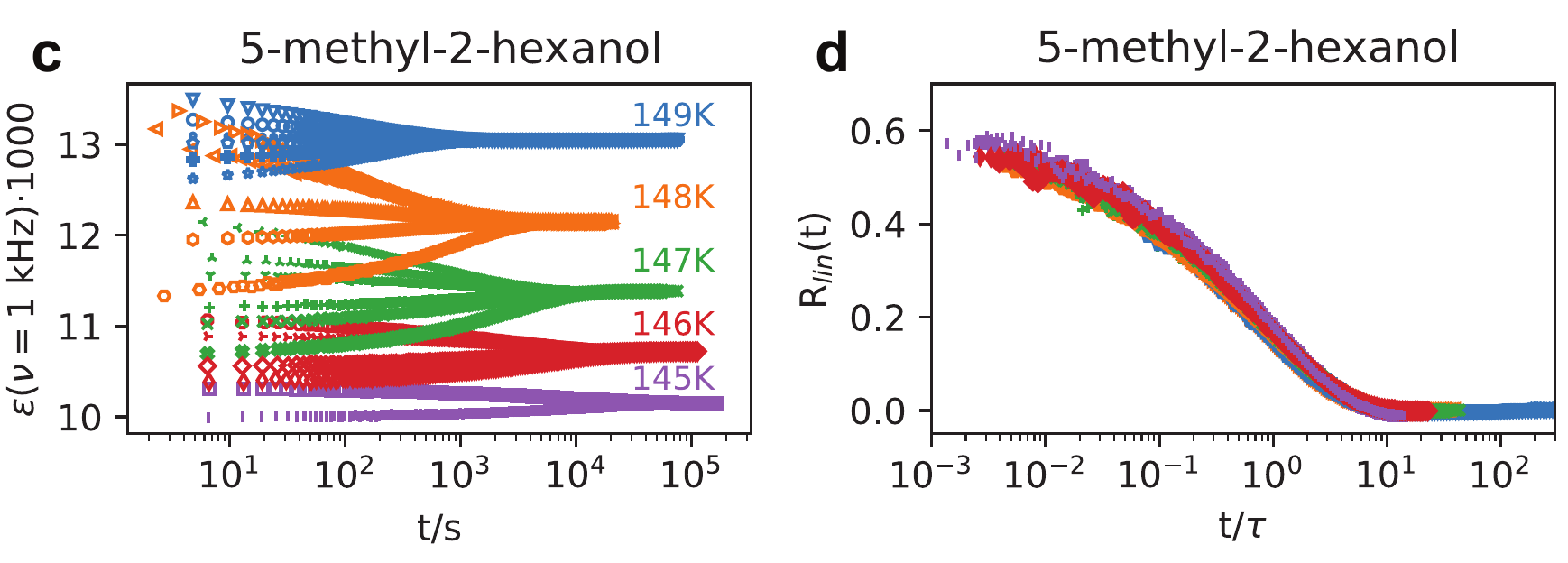}\\  
		\includegraphics[width=0.28\linewidth]{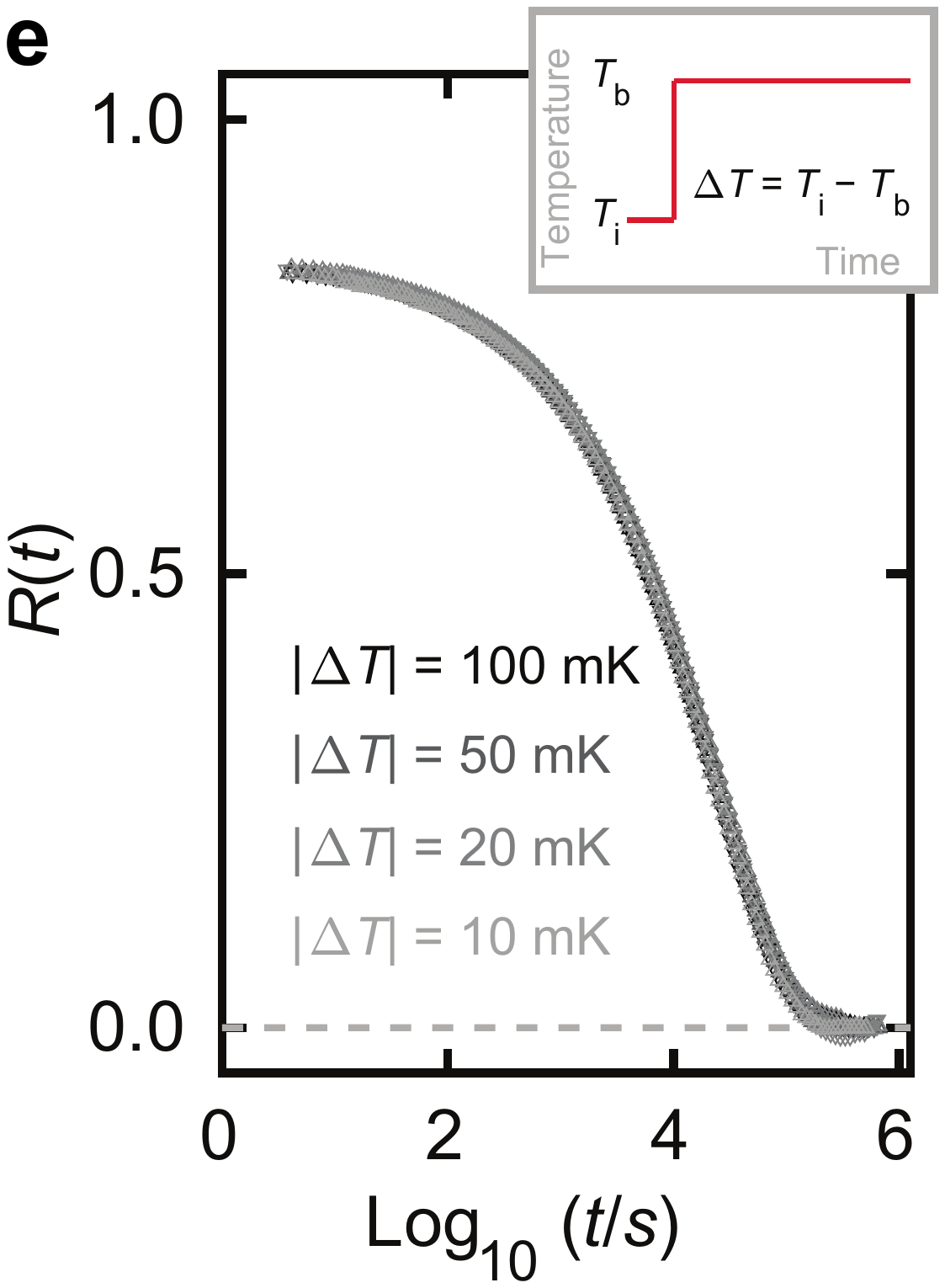}
		\includegraphics[width=0.28\linewidth]{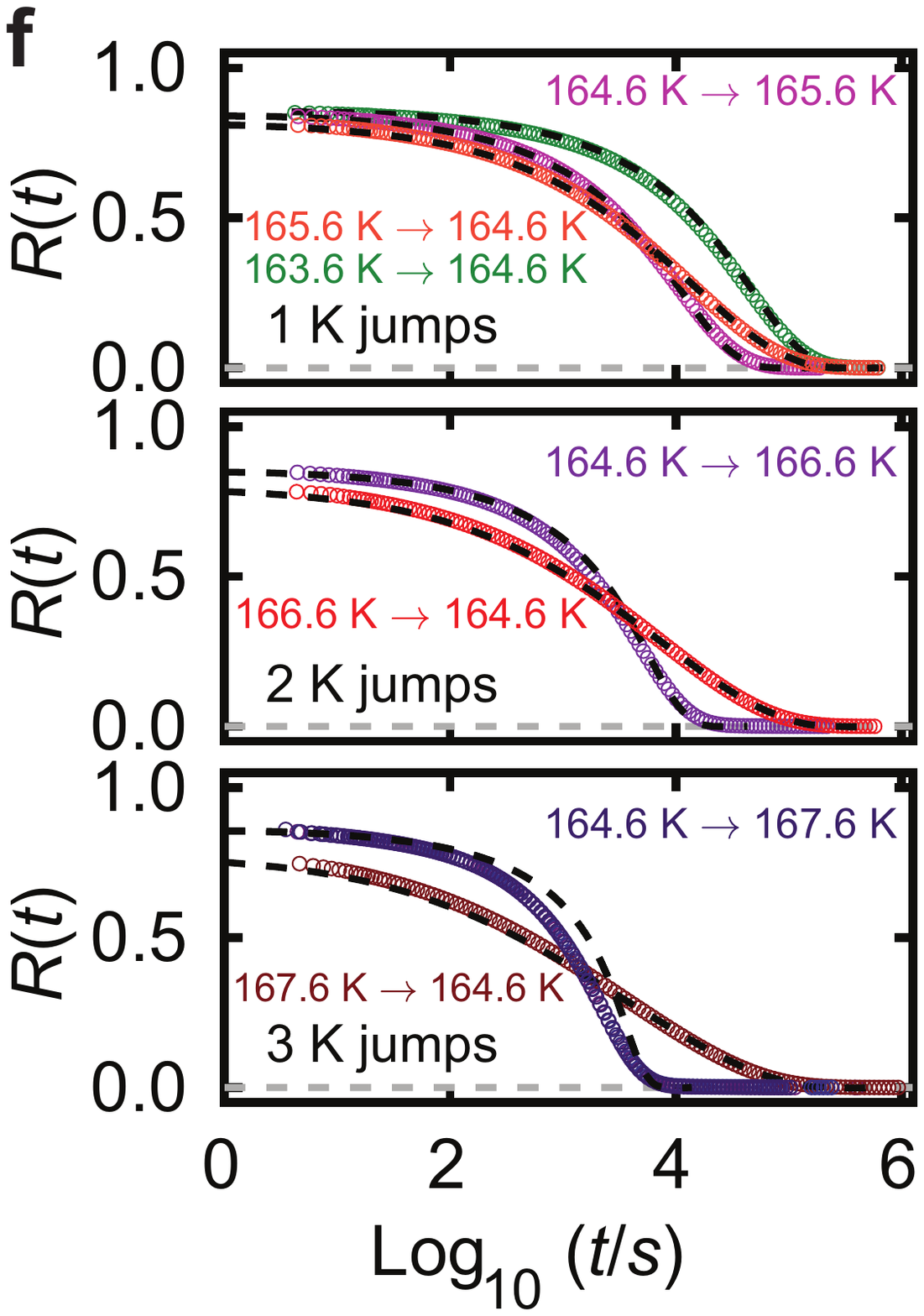}
		\caption{\protect\begin{minipage}{0.95\linewidth} \footnotesize\baselineskip=12pt
				\rightskip=0pt plus 0pt \leftskip=0pt \parfillskip=0pt plus 1fil
				Tests of SPA.
				(a) Capacitance of glycerol in the kHz region converted to a change in fictive temperature, $\Delta T_f$, plotted as $\Delta T_f/\Delta T$ for up jumps to $T_1=T_0+\Delta T$ for samples first equilibrated at $T_0$. The time axis is normalized by the equilibrium relaxation time at $T_1$, $\tau_\alpha(T_1)$. Adapted with permission from Ref. \onlinecite{hen24}.
				Panel (b) shows the data of (a) replotted as a function of the SPA material time characterized by the aging rate of \eq{eq:SPA_gamma}. Adapted with permission from Ref. \onlinecite{hen24}.
				(c) Imaginary part of the dielectric constant at 1 kHz of a monoalcohol after up and down jumps (magnitude below 3 K) to the indicated temperatures. Adapted with permission from Ref. \onlinecite{gab25}.
				(d) shows the normalized relaxation functions in the linear aging limit predicted from the data of (c) using SPA, plotted as a function of time relative to the equilibrium liquid relaxation time $\tau$. This is equivalent to plotting the data as a function of the SPA material time. Adapted with permission from Ref. \onlinecite{gab25}.
				(e) Normalized relaxation functions of the real part of the capacitance at 10 kHz of the organic liquid 4-vinyl-1,3-dioxolan-2-one (VEC) for small temperature jumps to 164.6 K, demonstrating the existence of a linear aging limit. Adapted with permission from Ref. \onlinecite{rie22} [licensed under CC BY 4.0].
				(f) shows SPA predictions (dashed curves) based on the linear-limit aging data of panel (e) and corresponding data (colored curves) for 1 K, 2 K, and 3 K temperature jumps. Adapted with permission from Ref. \onlinecite{rie22} [licensed under CC BY 4.0].
			\end{minipage}\label{fig:SPA_lin}}
	\end{figure}

	\section{Single-parameter aging}\label{sec:SPA}
	
	Is there a minimal, yet realistic model of physical aging? Clearly, such a model should involve a material time, but is it possible to replace \eq{eq:nar_gamma} by a simpler expression and do without the fictive-temperature concept? Can one, moreover, avoid postulating a mathematical expression for the convolution kernel and base predictions directly on measured data? Single-parameter aging (SPA) \cite{hec15,roe19,hec24} is motivated by these questions.
	
	The SPA assumption is that some unspecified parameter $Q$ controls both the measured quantity $X$ and the aging-rate activation energy over temperature \cite{hec15}. It is further assumed that first-order Taylor expansions apply throughout because the changes of $X$, of the activation energy, and of the temperature all are small  \cite{hec15}. Eliminating $Q$ one concludes that the change of $\gamma$'s activation energy over temperature compared to its equilibrium value at a reference temperature, $T_0$, is proportional to the change of $X$, i.e., to $\Delta X(t)=\Delta X(0)R(t)$ in which $\Delta X(0)\propto\Delta T$ where $\Delta T$ is the temperature change. Thus $\Delta X(t)\propto \Delta T R(t)$, and thereby the SPA first-order Taylor-expansion framework leads to the following expression for the aging rate \cite{hec24}
	
	\be\label{eq:SPA_gamma}
	\gamma
	\,=\,\gamma_{\rm eq}e^{-c\Delta T R}\,.
	\ee
	Here $c$ is a constant and $\gamma_{\rm eq}$ is the relaxation rate of the equilibrium metastable liquid at $T_0$ (we here and henceforth follow the general physics convention for the definition of $\Delta T$, although in the materials-science aging literature, final minus initial temperature is often denoted by $-\Delta T$). 
	
	What is the physical interpretation of the constant $c$? This is not yet entirely clear, but we note the following. In almost all cases, the normalized relaxation function $R(t)$ goes monotonously from unity at short times to zero at long times (an exception is when aging is studied by monitoring the $\beta$-relaxation loss-peak frequency \cite{dyr03,hec15}), and the aging rate after a temperature jump is expected to lie between the equilibrium relaxation rates of the initial and final temperatures. Since \eq{eq:SPA_gamma} implies that $\gamma$ changes by at most a factor of $\exp(c\Delta T)$, the constant $c$ should correlate with the liquid's fragility \cite{ang95}: the more temperature dependent the equilibrium relaxation time is, the larger one expects $c$ to be. 
	
	To arrive at the fundamental SPA prediction, consider a jump from a state of equilibrium to the temperature $T_0$ carried out at $t=0$. In this case the TN expression \eq{eq:TN} leads to $\Delta X(t)=\phi(\xi)\Delta T$ in which $\xi=\xi(t)$. This implies $R=R(t)\equiv\Delta X(t)/\Delta X(0)=\phi(\xi)\Delta T/\Delta X(0)\propto \phi(\xi)$. Inverting, one concludes that $\xi(R)$ is the same function for all temperature jumps. Thus for a given $R$, a certain change $dR$ corresponds to the same increase of the material time for all jumps. This increase is related to the time increase by $d\xi=\gamma(R)dt$ in which $\gamma(R)$ is given by \eq{eq:SPA_gamma}. For two jumps, $1$ and $2$, with times $t_1$ and $t_2$ corresponding to the same $R$, the same change $dR$ is therefore obtained if $\gamma_1(R)dt_1=\gamma_2(R)dt_2$. This implies \cite{hec15,roe19,hec24} 
	
	\be\label{eq:SPA}
	dt_2
	\,=\,e^{c(\Delta T_2-\Delta T_1)R}\,dt_1\,.
	\ee
	Thus SPA predicts the normalized relaxation function of jump $2$ from that of jump $1$ by scaling each time step with an $R$-dependent factor. This procedure is straightforward to implement directly on experimental data.
	
	A few brief notes: 1. From temperature jump data one can numerically integrate \eq{eq:SPA_gamma} to get the material time and then find $c$ from the requirement that $R(\xi)$ is the same for all jumps. 2. An integral equation exists for determining $c$ from data on two temperature jumps \cite{hec15}. 3. \Eq{eq:SPA} is easily generalized to calculating the results of one temperature jump from a jump going to a different temperature \cite{roe19}. 4. The weakly nonlinear SPA case can be solved analytically \cite{meh22b}.
	
	SPA predictions are compared to data in \fig{fig:SPA_lin}. Panel (b) plots $1-R(t)=\Delta T_f(t)/\Delta T$ of the glycerol dielectric aging data of panel (a) as a function of the SPA material time, demonstrating good though not perfect collapse. Such a lack of perfect collapse is not unusual when material-time predictions are compared to experiment, compare e.g. \fig{fig:swamy}(b). The monoalcohol data of panel (c) are converted into the predicted linear-limit aging response in panel (d) using \eq{eq:SPA}. \Fig{fig:SPA_lin}(e) shows the normalized relaxation function for dielectric data on the organic liquid VEC for very small temperature jumps, demonstrating again the existence of a linear limit. Via SPA these data allow one to predict non-linear jumps; in (f) the predictions for the jumps are the dashed curves while the data are colored.

	\begin{figure}[ht!]
		\centering
		\includegraphics[width=0.3\linewidth]{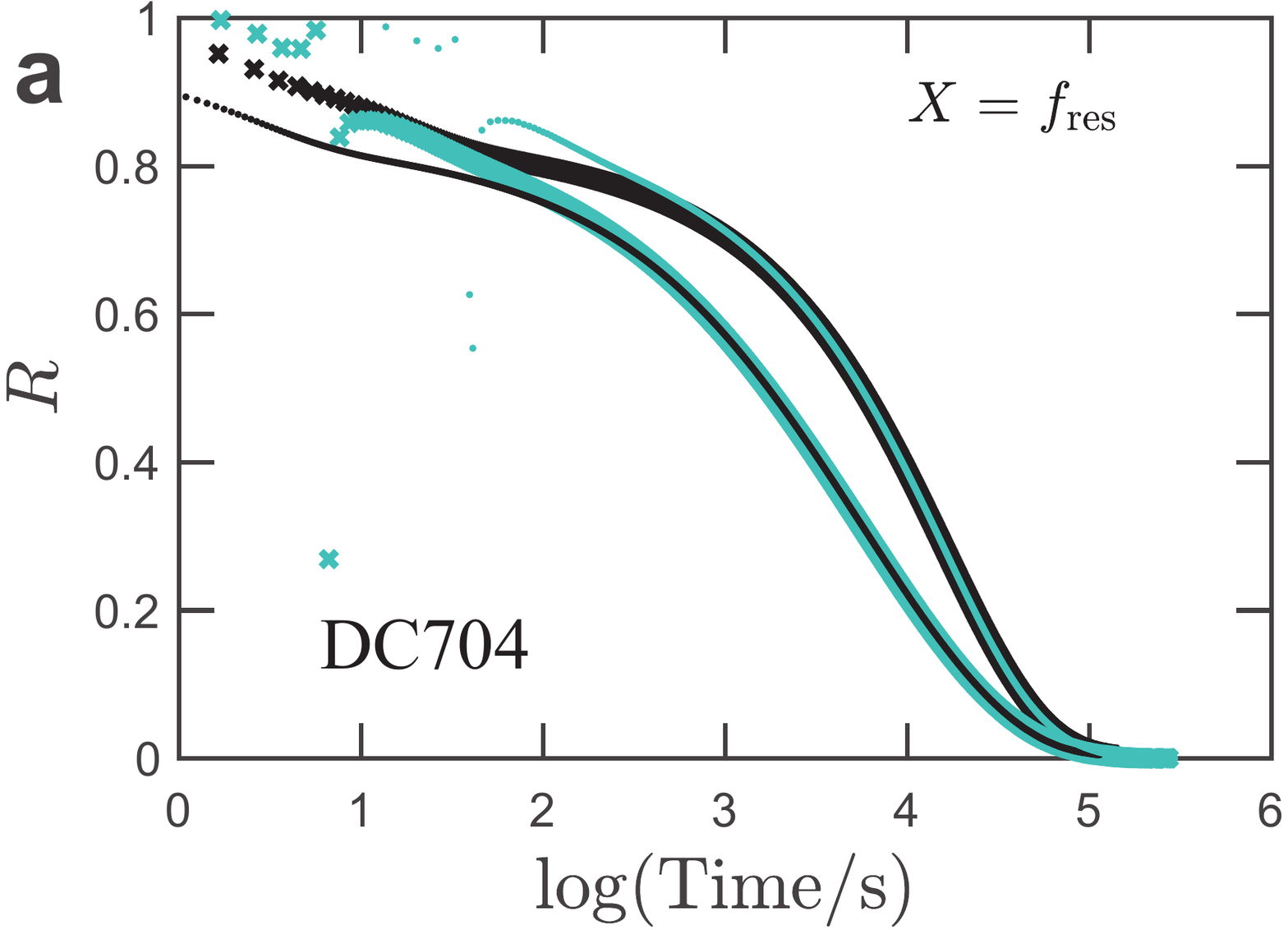}
		\includegraphics[width=0.3\linewidth]{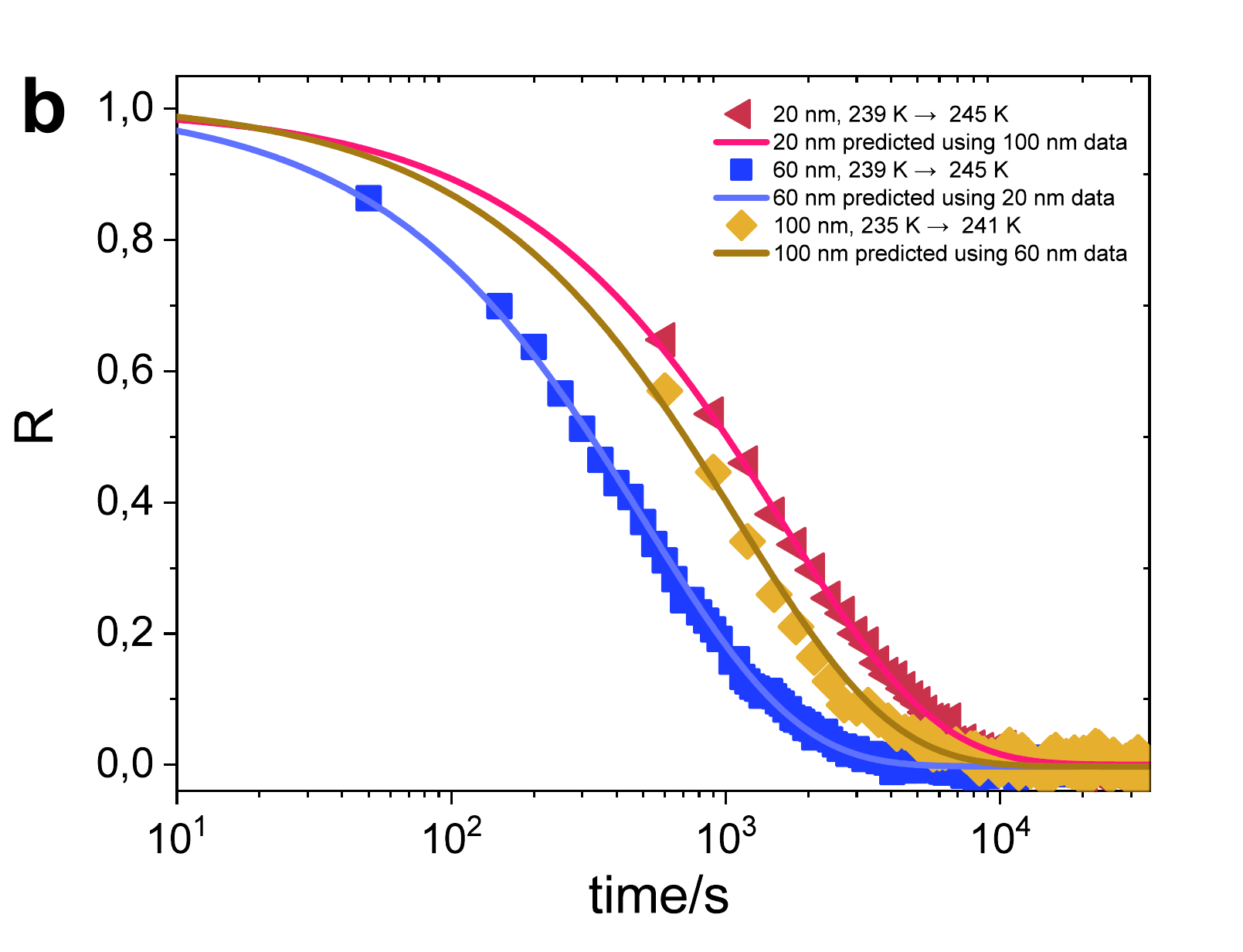}
		\includegraphics[width=0.4\linewidth]{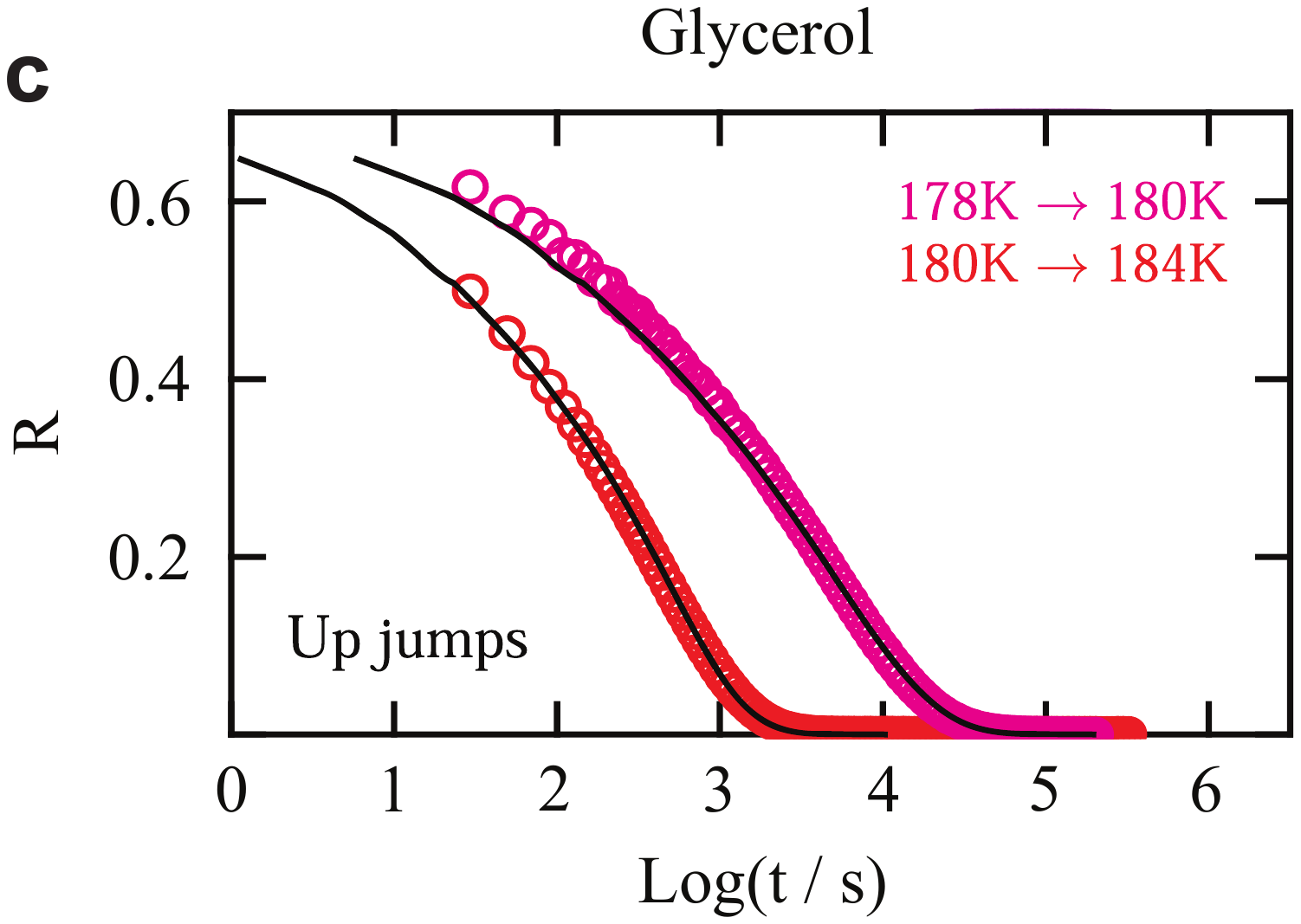}  
		\includegraphics[width=0.35\linewidth]{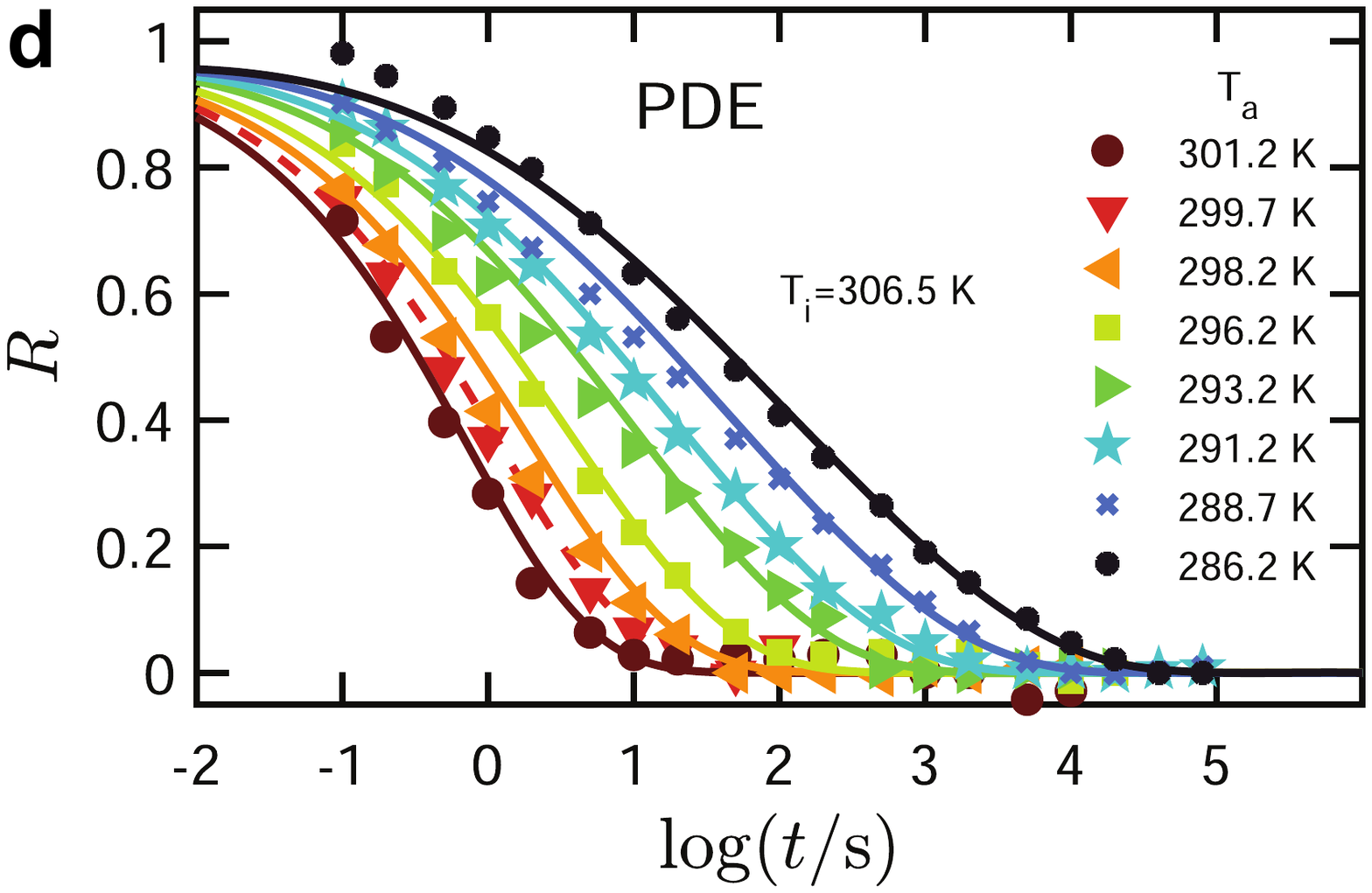}
		\includegraphics[width=0.45\linewidth]{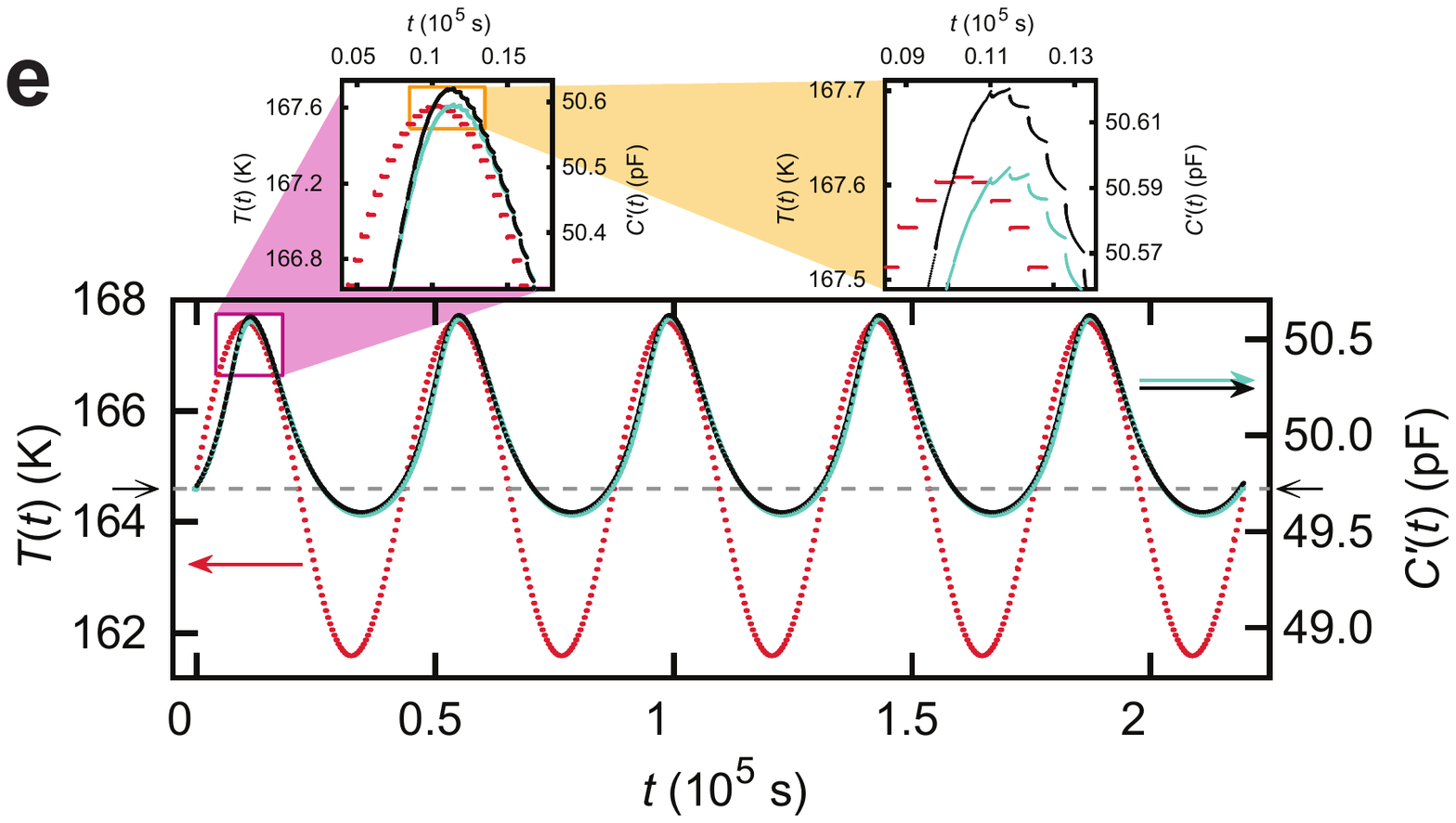}  
		\caption{\protect\begin{minipage}{0.95\linewidth} \footnotesize\baselineskip=12pt
				\rightskip=0pt plus 0pt \leftskip=0pt \parfillskip=0pt plus 1fil
				Tests of SPA. II.
				(a) Normalized relaxation functions for the mechanical resonance frequency ($\sim 360$ kHz) of the silicone oil DC704, probing the high-frequency plateau shear modulus, after 1.5 K magnitude jumps to 207 K. The crosses are the data, the small dots are the predictions based on \eq{eq:SPA} for the same-color data. Adapted with permission from Ref. \onlinecite{hec15}.
				(b) Normalized relaxation functions of the dielectric loss-peak position for a nanoconfined polymer, PMPS (compare \fig{fig:examples}(e)). The full curves are SPA predictions based on relaxation curves at different pore sizes. Adapted with permission from Ref. \onlinecite{cha25} [licensed under CC BY 4.0].
				(c) Normalized relaxation function of the logarithm of the dielectric loss at 0.1 Hz of glycerol for two jumps versus SPA predictions (black curves) based on a jump from 176 K to 180 K (\fig{fig:nonlin}(c)). Adapted with permission from Ref. \onlinecite{roe19}.
				(d) Normalized relaxation functions of the enthalpy of phenolphthalein dimethyl ether (PDE) after down jumps from $T_i$=306.5 K to the indicated final temperatures, $T_a$, monitored after a wait. The full curves are SPA predictions. Adapted with permission from Ref. \onlinecite{hec24} based on data from Ref. \onlinecite{dil23}.
				(e) Capacitance response of VEC induced by a sinusoidal temperature variation of half a day period (red). The light turquoise points are the capacitance data and the black curves are the SPA predictions based on the linear-response aging data shown in \fig{fig:SPA_lin}(e). Adapted with permission from Ref. \onlinecite{rie22} [licensed under CC BY 4.0].
			\end{minipage}
			\label{fig:SPA_nonlin}}
	\end{figure}

	\Fig{fig:SPA_lin} presented ``nonlinear-to-linear'' ($\Delta T_2=0$) and ``linear-to-nonlinear'' ($\Delta T_1=0$) SPA predictions versus experimental data; using the fluctuation-dissipation theorem the latter has been extended to ``equilibrium-fluctuations-to-nonlinear'' SPA predictions fitting simulation data well \cite{rie22}. \Fig{fig:SPA_nonlin} presents further SPA tests with (a)-(d) comparing ``nonlinear-to-nonlinear'' predictions to data. Panel (a) shows the normalized relaxation function $R(t)$ of the silicone oil DC704 based on measurements of a mechanical resonance frequency (probing the high-frequency plateau shear modulus $G_\infty$) after temperature jumps of magnitude 1.5 K. The large crosses are the data, the small dots are the SPA predictions for one jump based on the other jump. Panel (b) shows $R(t)$ for dielectric loss-peak frequencies after temperature jumps, probing pore adsorption/desorption of a polymer. The full curves are SPA predictions based on different pore sizes (20-100 nm). Panel (c) shows $R(t)$ low-frequency dielectric-loss data of glycerol for two temperature jumps and the SPA prediction (black curves) based on a jump from 176 K to 180 K (\fig{fig:nonlin}(a)). Panel (d) shows normalized enthalpy relaxation data of PDE for sizable down jumps and the SPA prediction (black). Finally, (e) shows dielectric data for VEC for a 3 K sinusoidal temperature variation (red). Data are the turquoise points while the SPA prediction based on the linear aging response of \fig{fig:SPA_lin}(e) is in black. Note that the first period differs slightly from the subsequent ones, a transient behavior that is reproduced by SPA.
	
	In view of its mathematical simplicity, the overall conclusions based on \fig{fig:SPA_lin} and \fig{fig:SPA_nonlin} is that SPA works well for small and moderate temperature jumps. The name ``single-parameter aging'' refers to the existence of the single quantity, $Q$, which controls both the measured quantity $X$ and the aging-rate activation energy over temperature. In some papers, the term SPA has come to imply that there is only one parameter, $c$, in the description. -- It should be emphasized that the exponential dependence of $\gamma$ on $X$ of \eq{eq:SPA_gamma} is not new; it goes back to Tool's 1946 expression \eq{eq:tool} and was used by Kovacs and co-workers in their 1979 foundational paper on polymer aging \cite{kov79}.

	\section{The theoretical physics of aging}\label{sec:linearandMT}
	
	This section discusses physical aging from a purely theoretical point of view and can be skipped by readers mainly interested in applications.
	
	\subsection{The triangular relation}
	
	Independent of the progress in the 1970s on modeling oxide-glass and polymer aging, theorists studied aging of systems that never reach equilibrium like spin glasses quenched from infinite to zero temperature. In 1994 a groundbreaking  paper by Cugliandolo and Kurchan appeared, which introduced a conception that in hindsight is closely related to the material-time reasoning \cite{cug94}. The idea was that the proper measure of a time interval ``is not the wall clock in the laboratory'' giving $t_2-t_1$, but the value of the spin time-autocorrelation function $\langle S(t_1)S(t_2)\rangle$ \cite{cug94,cha07,cug24}. Adopting a mean-field description of the aging system, Cugliandolo and Kurchan derived the \textit{triangular relation}, which states that for any three times $t_1<t_2<t_3$, if two time-autocorrelation functions are known, the value of the third one is uniquely determined. Specifically, if $C_{12}$ abbreviates the $t_1,t_2$ time-autocorrelation function, etc, the triangular relation states that a function $f$ exists such that
	
	\be\label{eq:triang}
	C_{13}
	\,=\,f(C_{12},C_{23})\,.
	\ee
	\Eq{eq:triang} has been validated in computer simulations \cite{cha02,boh24,ama26}. Measuring time-autocorrelation functions experimentally during aging is challenging because one cannot use the standard procedure of time averaging in order to improve the statistics. Using a camera as detector in dynamic light scattering (DLS) experiments, the many pixels of the camera recently allowed for performing reliable ensemble averaging during aging, leading to an experimental verification of \eq{eq:triang} \cite{boh24}. The camera technique has also been applied to XPCS aging experiments on metallic glasses \cite{gio16,boh26}. 
	
\begin{figure}[ht!]
		\centering
		\includegraphics[width=0.55\linewidth]{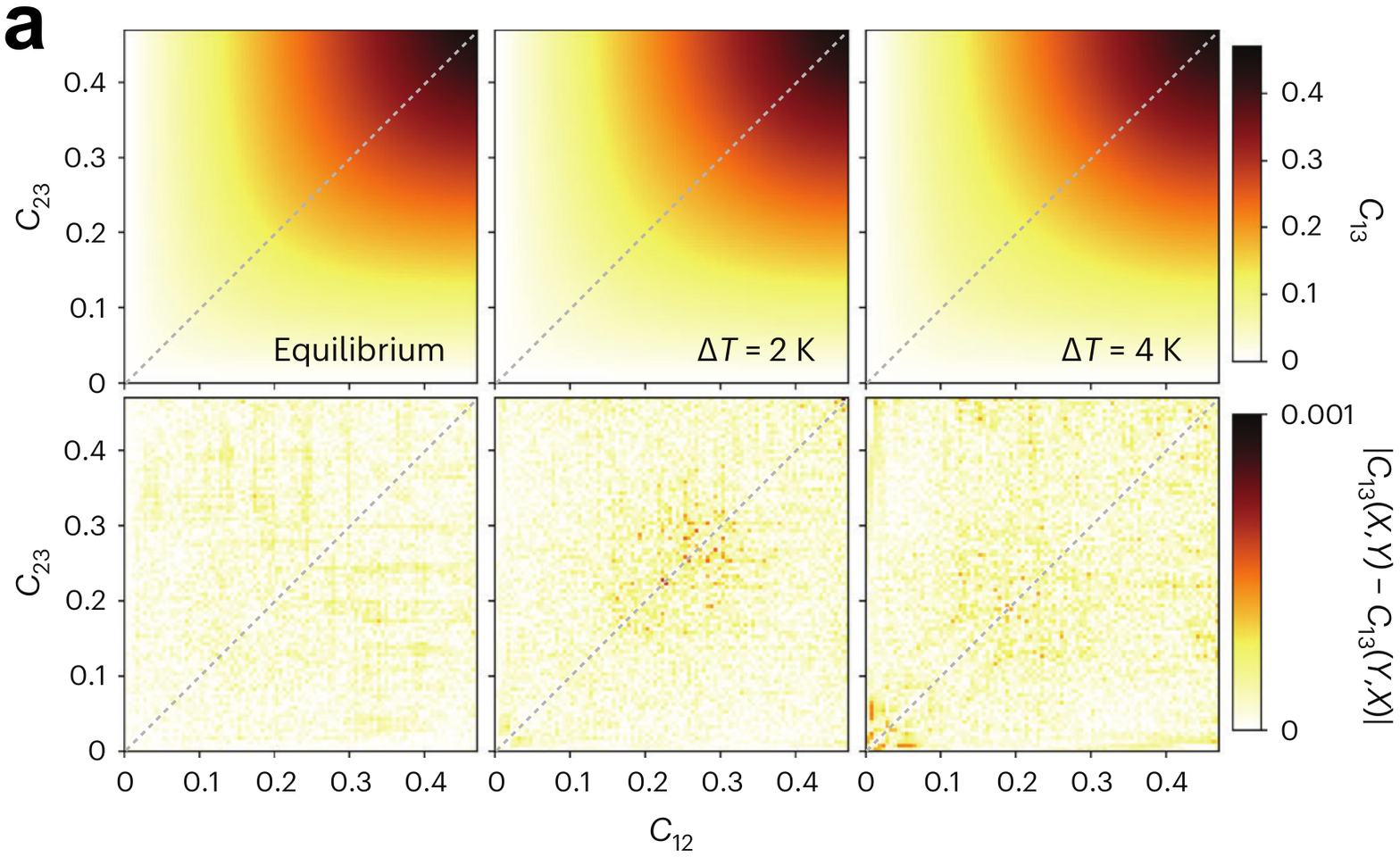} \\
		\includegraphics[width=0.35\linewidth]{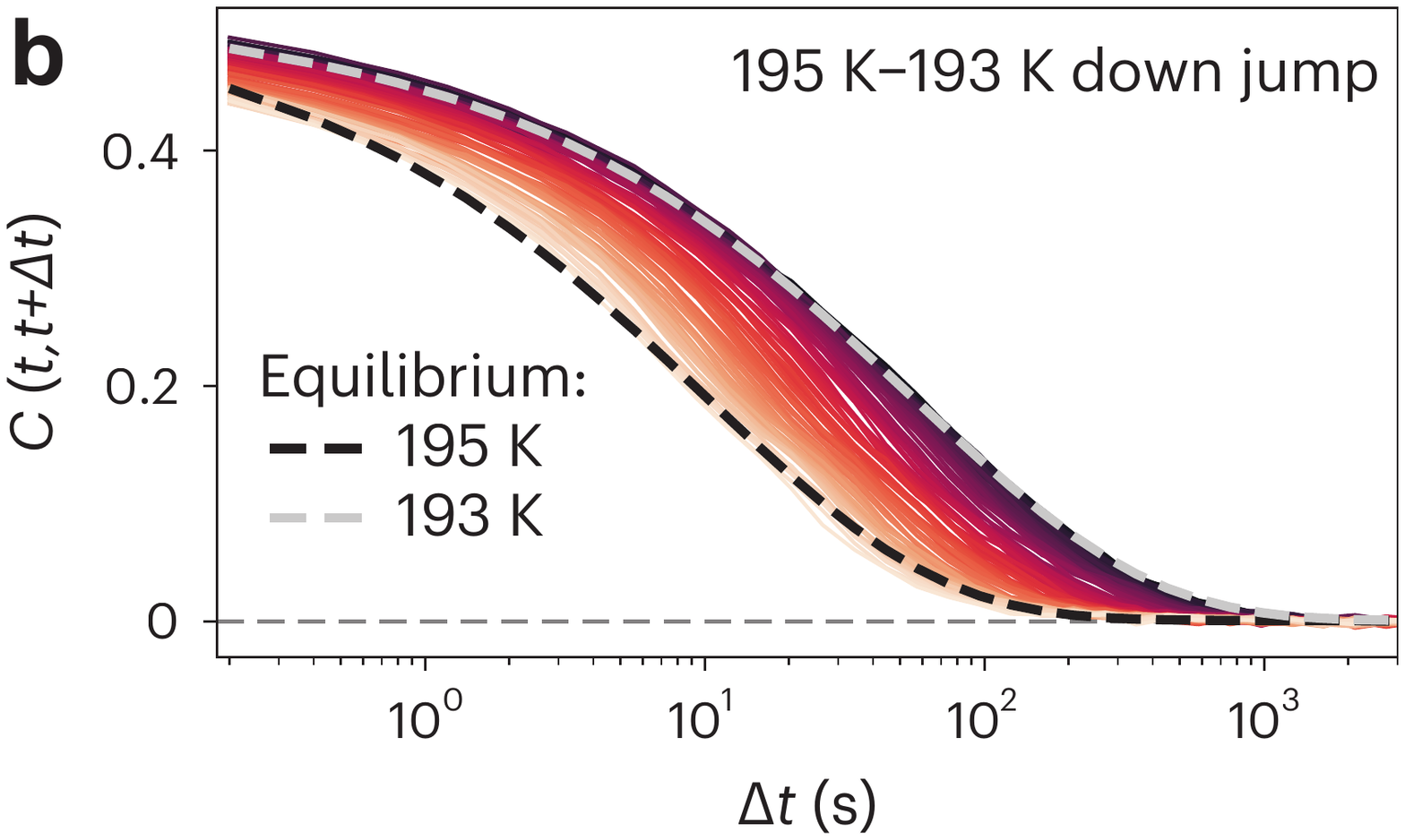}
		\includegraphics[width=0.33\linewidth]{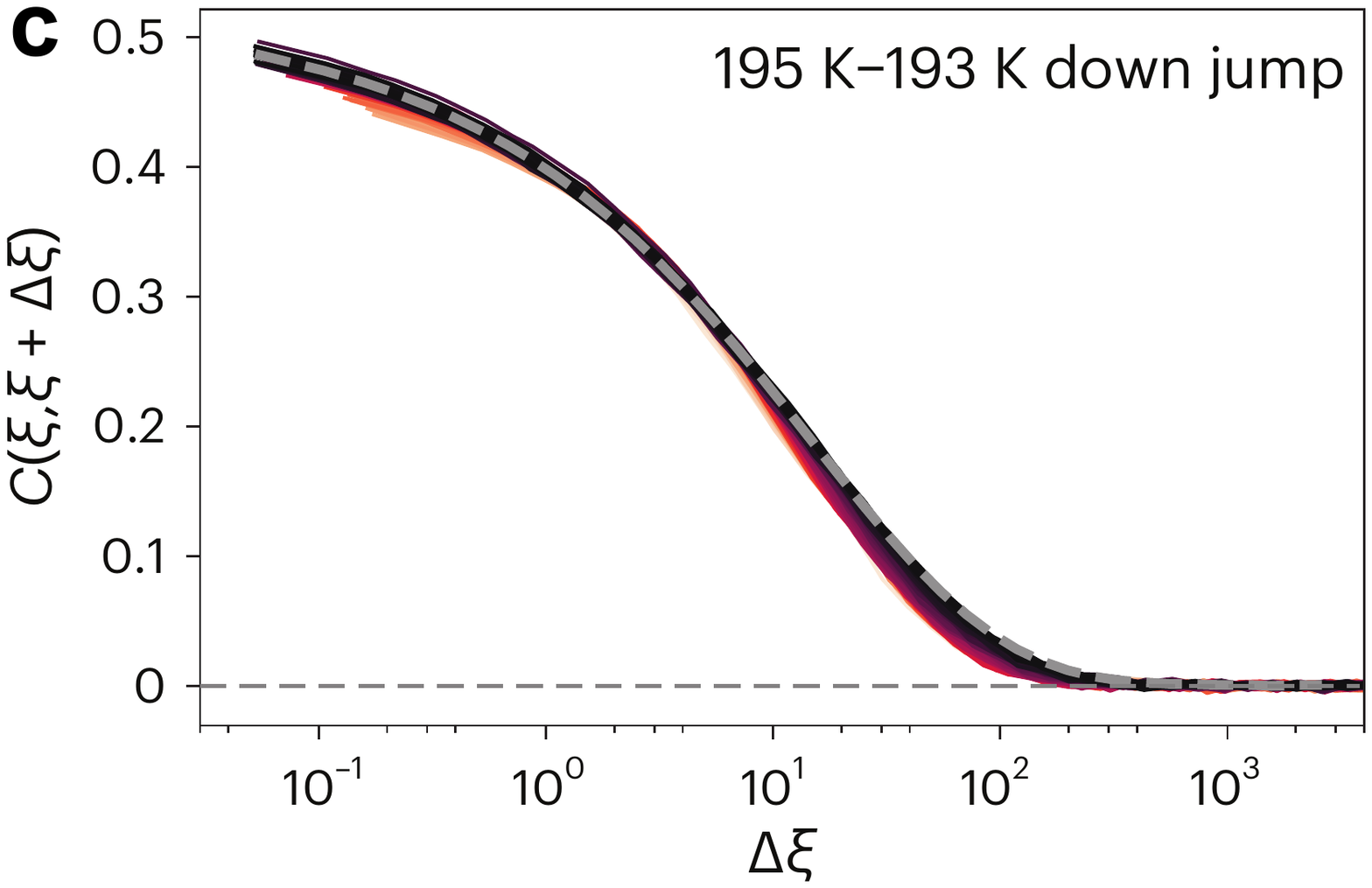}  
		\includegraphics[width=0.37\linewidth]{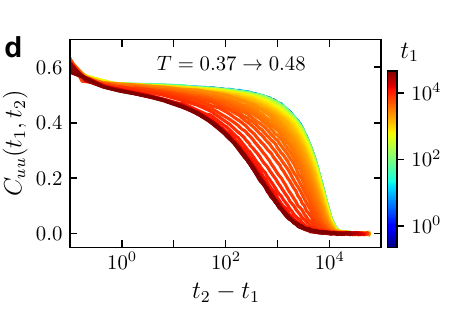}
		\includegraphics[width=0.37\linewidth]{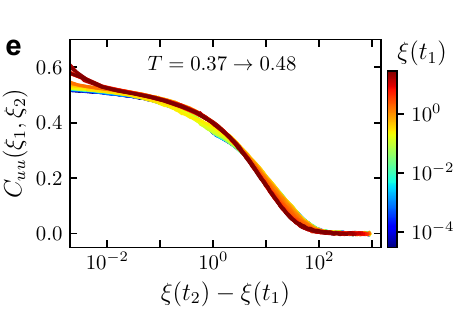}
		\caption{\protect\begin{minipage}{0.95\linewidth} \footnotesize\baselineskip=12pt
				\rightskip=0pt plus 0pt \leftskip=0pt \parfillskip=0pt plus 1fil
				Experimental and simulation results on the material time.
				(a) The three upper panels show equilibrium and temperature-jump data for the normalized light-intensity time-autocorrelation function $C_{13}\equiv C(t_1,t_3)$ (color) of 1-phenyl-1-propanol, plotted versus $C_{12}$ and $C_{23}$. The lower panels show that the deviations from symmetry of the function $f$ in \eq{eq:triang} are insignificant. Adapted with permission from Ref. \onlinecite{boh24}.
				(b)-(c) By evaluating $\xi(t)$ in a step-by-step manner from \eq{eq:aut_mt}, data for the normalized time-autocorrelation function shown in (b) are replotted in (c) as a function of the material time for which a collapse is predicted. Adapted with permission from Ref. \onlinecite{boh24}.
				(d)-(e) Using the same method for evaluating $\xi(t)$ in a simulation of a binary Lennard-Jones system for a large temperature up jump. There is a good, but not perfect data collapse. Adapted with permission from Ref. \onlinecite{ama26}.
			\end{minipage}\label{fig:mater_time}}
	\end{figure}

	The upper three panels of \fig{fig:mater_time}(a) show light-intensity time-autocorrelation function data of 1-phenyl-1-propanol in equilibrium and for aging upon 2 K and 4 K temperature jumps, confirming the triangular relation. The figures are very similar, which is consistent with the proposition that aging in a sense takes place close to equilibrium \cite{fra00}. Indeed, the lower panels show that the function $f$ of \eq{eq:triang} is symmetric to a very good approximation, pointing to an element of time reversibility during aging \cite{boh24,oby24}.

	The triangular relation is consistent with the material-time concept. To see this, note first that \eq{eq:triang} applies trivially in equilibrium: By time-translational invariance $C_{12}$ is here a function of $t_2-t_1$, etc. Thus knowing $C_{12}$ and $C_{23}$ implies knowing $t_2-t_1$ and $t_3-t_2$, which determines $t_3-t_1$ and thereby $C_{13}$. Consider next an aging system. If there is a material time $\xi=\xi(t)$ and if the time-autocorrelation function of some observable is the ``proper measure of time'', one expects that for some function $H$ 
	
	\be\label{eq:aut_mt}
	C_{12}
	\,=\, H\big(\xi(t_2)-\xi(t_1)\big)\,.
	\ee
	This ``material-time translational invariance'' (MTTI) ansatz implies \eq{eq:triang} via an argument analogous to that for thermal equilibrium \cite{dyr15,dou22}. 
	
	\Eq{eq:aut_mt} allows for determining the material time as a function of time during aging by utilizing the fact that when a certain amount of material time has passed, the time-autocorrelation function has decayed to a certain value \cite{boh24,ama26}. MTTI and \eq{eq:aut_mt} was validated experimentally in Ref. \onlinecite{boh24}, compare \fig{fig:mater_time}(c) which plots the data of (b) as a function of the material time \cite{boh24}. A similar plot has been obtained for computer simulations of a large temperature up jump of a binary Lennard-Jones system (\fig{fig:mater_time}(d) and (e)).
	
	Ref. \onlinecite{boh24} found that there are no signs of irreversibility when aging data are plotted as a function of the material time rather than time \cite{boh24}. Because linear-response theory via the fluctuation-dissipation theorem is time reversible \cite{ons31,boc81}, this is to be expected if switching from time to material time truly linearizes the description (\eq{eq:TN}). The reversibility tests employed in Ref. \onlinecite{boh24} involve: 1) showing that the function $f$ of \eq{eq:triang} is symmetric to a good approximation (\fig{fig:mater_time}(a), lower panels), 2) a so-called ``visibility-graph'' analysis \cite{lac08}, and 3) a moving-window Fourier analysis investigating whether Fourier components change with time.

	\subsection{\textit{Distance-as-time} interpretation of the material time}
	
	What \textit{is} the material time? It has been suggested that the material-time change reflects the distance traveled in configuration space, the high-dimensional space of all atomic coordinates \cite{dyr15,dou22}. This idea takes inspiration from the experimental fact on equilibrium metastable liquids that if temperature is decreased, linear-response quantities slow down in concert \cite{jak12,roe21}. A simple way to understand this is to assume that all equilibrium time-autocorrelation functions are functions of the distance traveled in configuration space \cite{dyr94,ghi26}. The physical idea is that decorrelation takes place as time progresses \textit{because} the system moves away from its starting state. If the only important effect of lowering the temperature is that the equilibrium liquid's atoms/molecules move more slowly, then all linear-response loss peaks will move together on the logarithmic frequency axis \cite{jak12,roe21}.
	
\begin{figure}[ht!]
		\centering
		\includegraphics[width=0.3\linewidth]{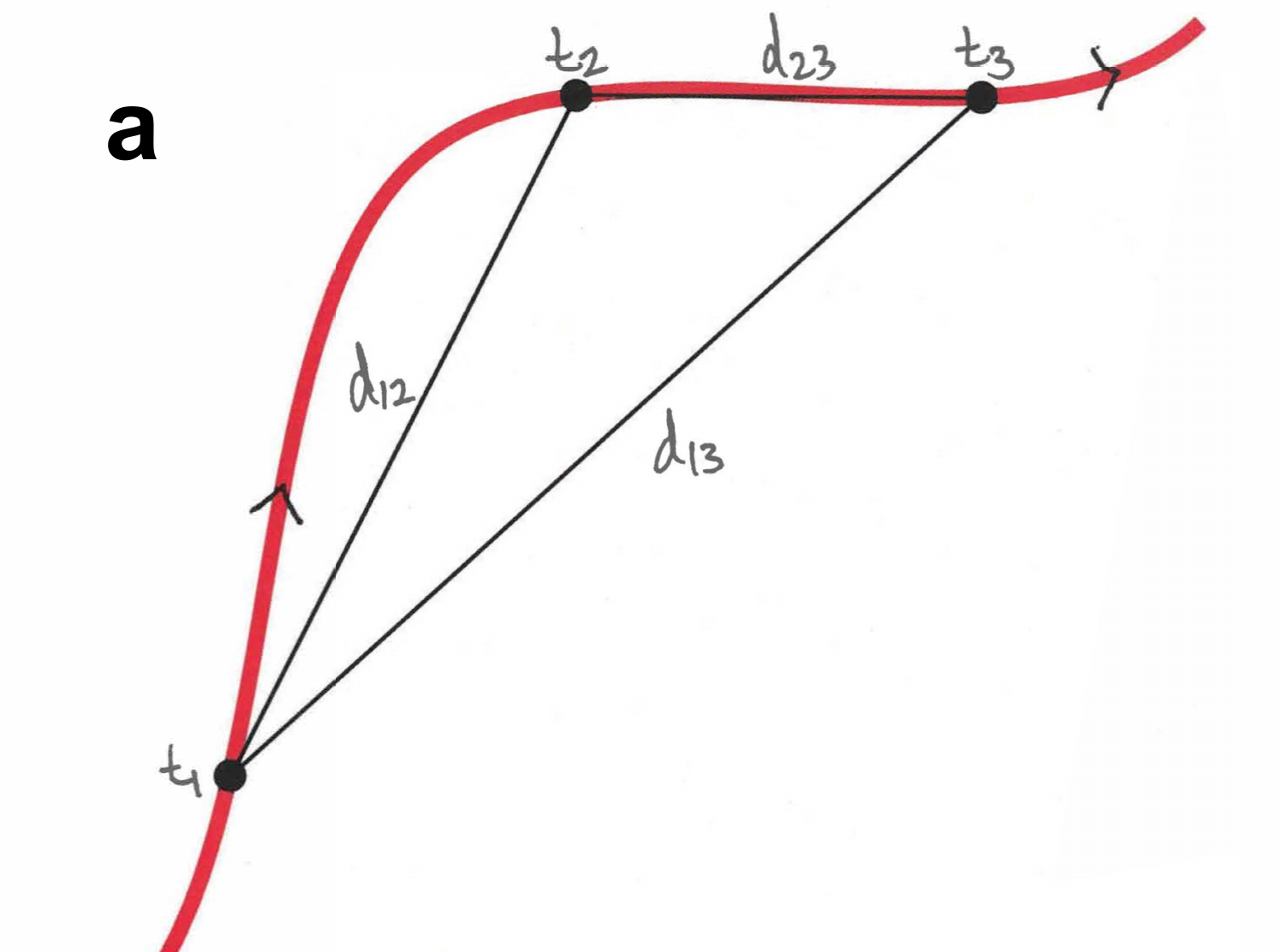}   
		\includegraphics[width=0.3\linewidth]{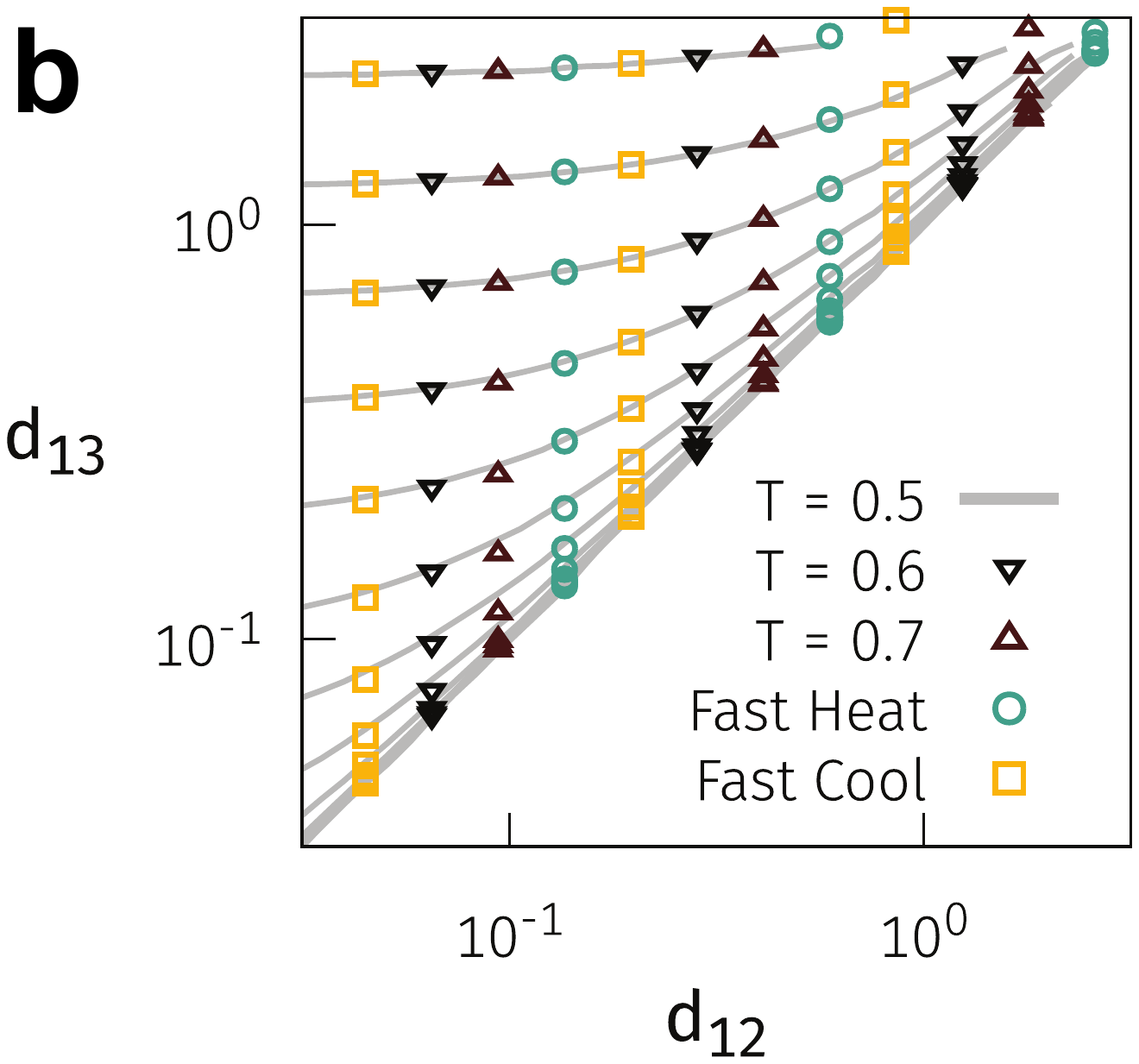}    
		\includegraphics[width=0.35\linewidth]{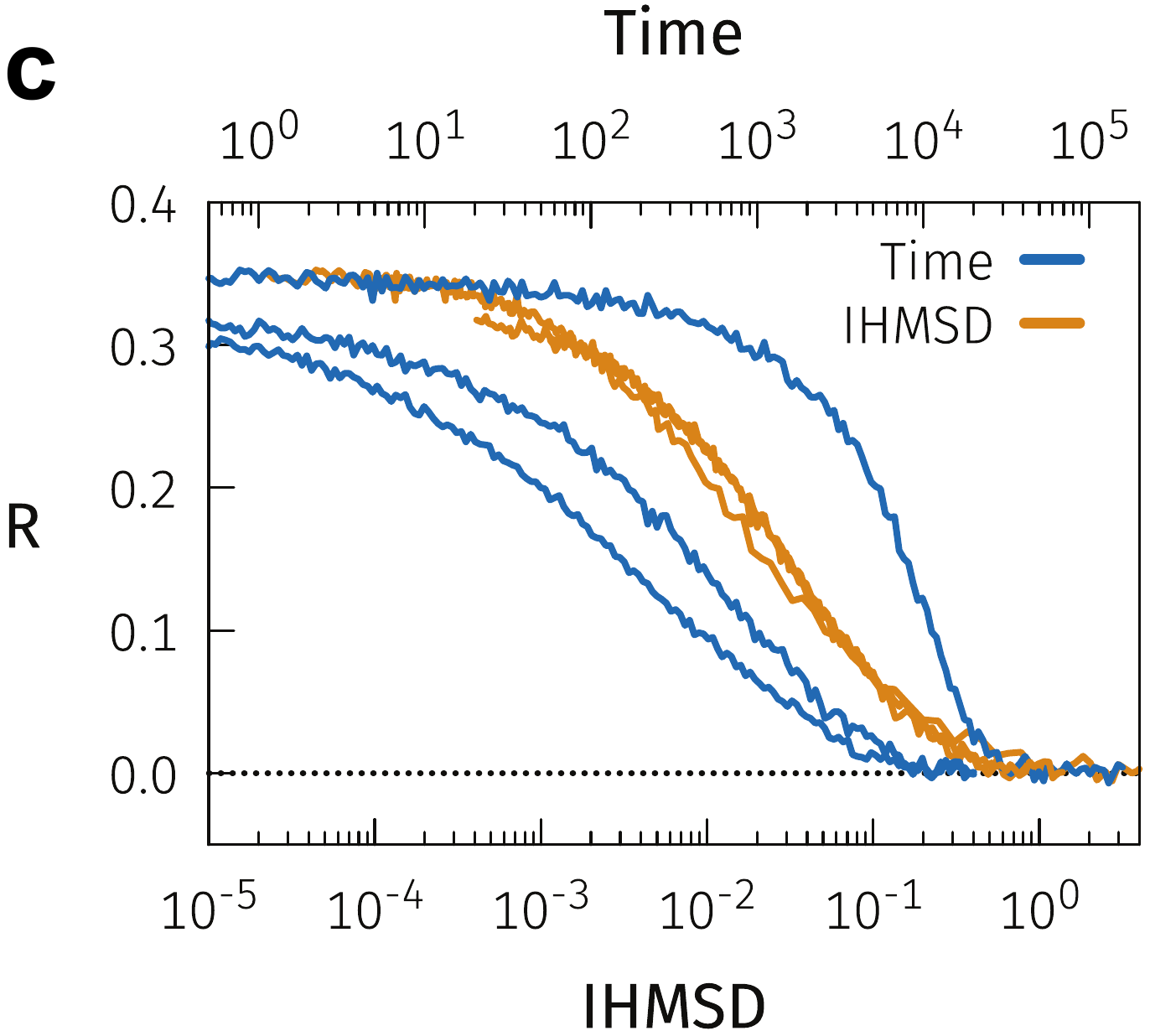}    
		\caption{\protect\begin{minipage}{0.95\linewidth} \footnotesize\baselineskip=12pt
				\rightskip=0pt plus 0pt \leftskip=0pt \parfillskip=0pt plus 1fil
				Distance-as-time interpretation of the material time.
				(a) Unique-triangle property. The red curve illustrates the system's trajectory in the high-dimensional configuration space. In equilibrium the distance $d_{12}$ is a function of the time difference $t_2-t_1$, etc, which implies that knowing any two distances in a triangle of configurations means knowing the third \cite{dyr15,dou22}. In the \textit{distance-as-time} philosophy the same geometric property is assumed to apply during aging, meaning that the basic geometry of the motion in configuration space is the same as in equilibrium.
				(b) Unique-triangle property in simulations of a binary Lennard-Jones system in relation to the inherent mean-square displacement. Referring to the configurations at three times $t_1<t_2<t_3$, the figure plots $d_{13}$ versus $d_{12}$ for fixed values of $d_{23}$ in equilibrium at three temperatures, as well as for two periodic cooling/heating protocols. Adapted with permission from Ref. \onlinecite{dou22}. The figure shows that the configuration-space geometry of motion is the same in equilibrium and out of equilibrium.
				(c) Normalized relaxation functions of the potential energy of the same system as in (b) for jumps to $T=0.45$ from $T=0.55$ and $T=0.50$ (lower blue data) and from $T=0.40$ (upper blue data). When these data are replotted as a function of the inherent harmonic-mean square displacement (``IHMSD''; light brown), a good collapse is observed. Adapted with permission from Ref. \onlinecite{dou22}.
			\end{minipage}\label{fig:unique_triangle}}
	\end{figure}

	The suggestion is that $\xi(t_2)-\xi(t_1)$ during aging likewise is determined by the distance between configurations $1$ and $2$, denoted by $d_{12}$ \cite{dyr15,dou22}. This \textit{distance-as-time} approach is closely related to the triangular relation \cite{cug94} because one may think of a time-autocorrelation function as providing a distance measure, with small values of the time-autocorrelation function corresponding to large distances \cite{cha07}. The distance analog of the triangular relation is then the following ``unique-triangle property'' \cite{dyr15,dou22}: For times $t_1<t_2<t_3$, knowledge of any two distances, e.g., $d_{12}$ and $d_{23}$, determines the third one, $d_{13}$. This property, which is illustrated in \fig{fig:unique_triangle}(a), like \eq{eq:triang} applies trivially in equilibrium due to time-translational invariance. 
	
	For reasons to become clear, we shall only consider ``MSD-type'' distance measures defined by the property that the distance between two configurations $1$ and $2$ in equilibrium becomes proportional to the time difference as it goes to infinity, i.e., 
	
	\be\label{eq:dist}
	d_{12}\propto t_2-t_1\,\,\, (|t_2-t_1|\to\infty)\,.
	\ee
	This is the case for the standard mean-square Euclidean distance for which a long-time diffusive regime is eventually arrived at, and it applies also for several other distance measures. If $\bR_1$ and $\bR_2$ are the configurations at time $t_1$ and $t_2$, respectively, the Euclidean distance with a well-defined thermodynamic limit is $d_{12}=(\bR_1-\bR_2)^2/N$ in which $N$ is the number of atoms/molecules in the system. The Euclidean distance measure is not optimal, however, because it has significant contributions from the vibrations on picosecond time scales \cite{dou22}.

	\Fig{fig:unique_triangle}(b) reports simulation data for a binary Lennard-Jones system. It tests the unique-triangle property for an alternative distance measure, the inherent mean-square displacement that measures the squared distance between two configurations on the trajectory in configuration space after quenching to their potential-energy minimum (``inherent state'' \cite{sti83,sch00a}). The figure shows the distance between configurations $1$ and $3$, $d_{13}$, as a function of $d_{12}$ for fixed values of $d_{23}$ for equilibrium simulations at three temperatures, as well as during two periodic heating-and-cooling protocols \cite{dou22}. The same unique-triangle property applies in all cases. \Fig{fig:unique_triangle}(c) tests how well a third distance measure, the ``harmonic-mean'' square displacement (IHMSD) weighting small inherent displacements higher than large ones, collapses $R(t)$ data for different temperature jumps. There is here a better collapse than for the inherent MSD \cite{dou22} (data not shown). This means that the slow particles are most important for the aging and thereby also for the main ($\alpha$) relaxation process of the metastable liquid, a fact that recently inspired to a ``double-percolation'' picture of the $\alpha$ and $\beta$ relaxation processes of glass-forming liquids \cite{dyr24,gao25}. 
	
	We now rewrite linear-response theory, \eq{eq:linresp}, in terms of any MSD-type distance measure. This cannot be done simply by assuming $t_2-t_1\,\propto\,d_{12}$, which rarely applies in equilibrium because most MSD-type distance measures have a superlinear short-time behavior. Instead we proceed as follows. Suppose the externally controlled generalized ``field'' is is denoted by $e_b(t)$ (temperature, electric field, shear stress, etc) and the output generalized ``charge'' by $q_a(t)$ (heat/entropy, dipole moment, shear displacement, etc). Then the standard linear-response expression is
	
	\be\label{eq:linresp2}
	\Delta q_a(t)
	\,=\,\int_{-\infty}^t \phi_{ab}(t-t')\,\delta e_b(t')\,.
	\ee
	This can be reformulated utilizing \eq{eq:dist} by selecting a time $t_0$ so far back in time that the time differences $t-t_0$ and $t'-t_0$ are both in the diffusive regime whenever $\phi_{ab}(t-t')$ differs significantly from zero. In that case, \eq{eq:dist} implies $d_{01}=C+\alpha (t_1-t_0)$ and $d_{02}=C+\alpha (t_2-t_0)$ for some constants $C$ and $\alpha$, leading to $t_2-t_1=(d_{02}-d_{01})/\alpha$. When substituted into \eq{eq:linresp2} this gives (with $\psi_{ab}(x)\equiv\phi_{ab}(x/\alpha)$ and where $d_{0t}$ is the distance between the configurations at the times $t_0$ and $t$), 
	
	\be\label{eq:linresp3}
	\Delta q_a(t)
	\,=\,\int_{-\infty}^t \psi_{ab}(d_{0t}-d_{0t'})\,\delta e_b(t')\,.
	\ee
	So far we have merely rewritten linear-response theory. The next step is to \textit{assume} that \eq{eq:linresp3} also applies during aging. If one then defines the material time by 
	
	\be\label{eq:dist_as_time}
	\xi(t)\equiv d_{0t}
	\ee
	and parametrize the path by $\xi$, \eq{eq:linresp3} becomes a generalized TN equation,
	
	\be\label{eq:TN_gen}
	\Delta q_a(\xi)
	\,=\,\int_{-\infty}^{\xi} \psi_{ab}(\xi-\xi')\,\delta e_b(\xi')\,.
	\ee
	In this way the material time takes the role of a \textit{geometric} property \cite{dyr15,dou22,oby24}. Note that a single clock controls the aging of all quantities.
	
	Any MSD-type distance measure can be used in the above reformulation of linear-response theory. When generalized to physical aging, however, the range of validity will differ among different distance measures. The challenge is to find the optimal distance measure, i.e., the one with the largest range of applicability away from equilibrium. Incidentally, the linear limit of \eq{eq:linresp3} implies time-temperature superposition (TTS) \cite{ols01,nis18,ric24}, as well as the above-mentioned fact that different linear-response functions upon cooling slow down in concert \cite{dou22}. 
	
	To summarize the \textit{distance-as-time} approach, if the material time is defined as the distance to a configuration of the distant past, then the TN formalism follows if the equation describing the equilibrium linear response situation applies also for aging (which depends on the choice of distance measure). This is consistent with the fact that the TN formalism usually works best for small and moderate temperature variations \cite{scherer,mck17,rie22}. Accordingly, this aging regime is \textit{pseudolinear} in the sense that the geometry of particle motion is the same as in thermal equilibrium, which is the message of \fig{fig:mater_time}(a) and \fig{fig:unique_triangle}(b). In the \textit{distance-as-time} philosophy, it is only when the ``wrong'' time variable is used -- the laboratory time -- that physical aging is strongly nonlinear and violates time-translational invariance \cite{dou22}.

	\section{Future perspectives}\label{sec:FP}
	
	``There is nothing as practical as a good theory'' said Kurt Lewin (1890-1947), a pioneering social psychologist, and the 1971 introduction of the material-time description of physical aging is an excellent illustration of this. It marked a milestone in the modeling of glasses and the glass transition, which quickly became a standard tool in both applications and fundamental research. There are still, however, a number of open questions in the field.
	
	Perhaps the most important outstanding problem is to identify the limits of the material-time description \cite{mck17,zhe17,boh26,ryk26,cha27}. This approach often breaks down for large temperature jumps, in particular for large up jumps \cite{lan24a,dil26}, although in some cases quite large jumps are well described by even the simplest material-time description, SPA \cite{hec24,ryk26}. Another open question is whether aging generally is better described if each aging quantity is given its own material time \cite{per22,hen24,cha27}. Recent computer simulations found minor improvements when several material times are allowed for \cite{ama26a}, but more work is needed to clarify the situation. A related question is to which degree the description is improved if local clocks are introduced \cite{cas07,avi11}. Although that constitutes a drastic expansion of scope, it makes good sense in view of the fact that all glass-forming liquids have significant dynamic heterogeneities, i.e., regions of slow and fast relaxation \cite{edi00,ric02,ric10,dynhet,oza23,rui23,vil23,men25,tan25}. 
	
	The attraction of the material-time description comes from the almost miraculous linearization of highly nonlinear aging data. Nevertheless, one may ask whether the description can be made more widely applicable by introducing nonlinear terms in the material-time description itself \cite{dyr15,moc24}, potentially addressing some of the shortcomings of the TN formalism. A separate and timely issue is how to describe deep glassy-state aging, i.e., aging that takes place much below $T_g$ \cite{str77,str78,nem03,can13a,zha13,zhe17,mor21,eli22,che23,can24,dil24,rie24,kor25,mei25,zha25,ngu26,sta26}. This kind of aging likely involves the Johari-Goldstein $\beta$ relaxation and/or other fast relaxation processes rather than the much slower $\alpha$ relaxation controlling aging around $T_g$ \cite{joh70,nem03,yu14,dil23,son23}, and it is not obvious that a material-time description can apply also in this case of two well-separated processes contributing to aging \cite{can24}.
	
	By Occam's razor SPA does not involve the fictive-temperature concept, and SPA provides the simplest realistic material-time-based theory of aging. SPA works well for many investigated temperature-jump situations, but it remains to be investigated whether SPA can always replace the standard TN formalism. Even the important case of a continuous cooling through the glass transition has not yet been investigated in the SPA approach. It is also an open question to which degree SPA applies for aging induced, e.g., by pressure or electric-field variations.
	
	What is the single parameter $Q$ of SPA? A simple possible answer refers to thermodynamics \cite{gra06,hec19}. In equilibrium, the three fundamental thermodynamic properties density, pressure, and temperature, are linked by the equation of state, reflecting the fact that only two of them are independent. During aging, however, these three thermodynamic quantities are independent. This means that if, e.g., pressure and temperature are controlled, the density may possibly take the role of the SPA single parameter $Q$ \cite{gra06,hec19}. Note, however, that, e.g., for enthalpy relaxation experiments this can only work if enthalpy and density age on the same time scale.
	
	The \textit{distance-as-time} approach provides a framework for defining the material time microscopically. It suggests that the standard material-time formalism is inherited from the linear limit of aging. This approach offers an explanation of why material-time descriptions often break down for large temperature jumps. The \textit{distance-as-time} theory of $\xi(t)$ is only useful, however, when the correct distance measure has been identified \cite{dou22}, which presents an important challenge for future work.
	
	What are the perspectives in relation to computer simulations of physical aging? While the long history of aging research has been dominated by experiments, often motivated by applications, simulations will increasingly help to clarify fundamental questions, both using the standard Molecular Dynamics approach \cite{nin17,ber23} and coarse-grained models \cite{she16,jin22}. In fact, several of the above questions will be difficult if not impossible to address experimentally, e.g., what is the correct distance measure for the \textit{distance-as-time} approach, the (possible) need for local clocks, or the (possible) existence of multiple material times.
	
	Finally, it would be interesting to know to which degree a material-time description can be applied beyond thermal aging, e.g., for other types of aging and/or for rheology \cite{roth,xin26}. Serious attempts have been made to link these two nonlinear relaxation phenomena via the same material time \cite{lus96}, e.g., in the so-called potential-energy clock model \cite{car04,ado07,ado09,roth}. Further work in this direction presents a promising direction of research.
	
	\begin{acknowledgments}
		Comments to the manuscript from Birte Riechers, Daniele Cangialosi, Daniele Sonaglioni, Isabella Gallino, John Mauro, Karolina Adrjanowicz, Linnea Heitmeier, Marceau Henot, O. S. Narayanaswamy, and Tina Hecksher, as well as technical assistance from Aude Amari, Greg McKenna, Heine Larsen, Jan Gabriel, and Tina Hecksher, are gratefully acknowledged. The author also warmly thanks Christian Knudsen for organizing a writing retreat to ``La Crua'' (Piemonte, Italy) where part of this paper was written. This work was supported by the Independent Research Fund Denmark through grant no. 5281-00148B.
	\end{acknowledgments}
	\vspace{1cm}
	\textbf{Conflicts of interest}\\
	The author declares to have no competing financial interests or personal relationships that could have appeared to influence the work reported in the paper.\\
	
	\textbf{AI use statement}\\
	Microsoft Copilot was used to generate two figures (Figs. 2 and 4(a)). All AI-assisted content was reviewed and verified by the author, who is responsible for the final manuscript.

\end{document}